\documentclass[runningheads,orivec]{llncs}

\usepackage[T1]{fontenc}

\usepackage{amsmath}
\usepackage{amsfonts}
\usepackage{amssymb}

\usepackage{xparse}
\usepackage[most]{tcolorbox}
\usepackage{enumitem}
\usepackage{microtype}

\usepackage{thmtools}
\usepackage{thm-restate}

\usepackage{xcolor}
\usepackage{hyperref}

\usepackage{cleveref}

\usepackage{placeins}
\usepackage{graphicx}

\usepackage{marvosym}

\tcbset{
  icprotocolbox/.style={
    sharp corners,
    colback=white,
    colframe=black,
    boxrule=0.4pt,
    left=6pt,
    right=6pt,
    top=5pt,
    bottom=5pt,
    boxsep=0pt,
    width=\linewidth,
    before skip=0pt,
    after skip=0pt,
    fontupper=\footnotesize
  }
}

\NewDocumentEnvironment{icprotocol}{O{h} m O{}}{%
  \begin{figure}[#1]%
  \centering
  \begin{tcolorbox}[icprotocolbox]%
}{%
  \end{tcolorbox}%
  \caption{#2}%
  \if\relax\detokenize{#3}\relax
  \else
    \label{#3}%
  \fi
  \end{figure}%
}

\NewDocumentEnvironment{icprotocol*}{O{h} m O{}}{%
  \begin{figure*}[#1]%
  \centering
  \begin{tcolorbox}[icprotocolbox]%
}{%
  \end{tcolorbox}%
  \caption{#2}%
  \if\relax\detokenize{#3}\relax
  \else
    \label{#3}%
  \fi
  \end{figure*}%
}

\newcounter{icromanstep}

\newlist{icsteps}{enumerate}{1}
\setlist[icsteps]{
  label=(\arabic*),
  ref=\arabic*,
  leftmargin=1.7em,
  labelwidth=1.25em,
  labelsep=0.25em,
  itemindent=0pt,
  itemsep=0.35em,
  topsep=0.15pt,
  parsep=0pt,
  partopsep=0pt,
  align=left,
  before=\setcounter{icromanstep}{0}
}

\newlist{icitems}{itemize}{2}
\setlist[icitems,1]{
  label={\ensuremath{\bullet}},
  leftmargin=1.25em,
  labelsep=0.35em,
  itemsep=0.08em,
  topsep=0.05em,
  parsep=0pt,
  partopsep=0pt
}
\setlist[icitems,2]{
  label={--},
  leftmargin=1.25em,
  labelsep=0.35em,
  itemsep=0.05em,
  topsep=0.05em,
  parsep=0pt,
  partopsep=0pt
}

\newcommand{\Step}[1]{%
  \item \textbf{#1.}\hspace{0.45em}%
}

\newcommand{\RStep}[1]{%
  \refstepcounter{icromanstep}%
  \item[(\roman{icromanstep})]%
  \if\relax\detokenize{#1}\relax
  \else
    \textbf{#1.}\hspace{0.45em}%
  \fi
}

\newcommand{\tuple}[1]{\ensuremath{[#1]}}
\newcommand{\sign}[2]{\ensuremath{\langle #1\rangle_{#2}}}

\newcommand{\vs}[1]{\ensuremath{\vec{\sigma}_{#1}}}

\title{Towards Achieving Incentive Guarantees for Proof-of-Stake BFT Consensus}
\titlerunning{Towards Achieving Incentive Guarantees for PoS-BFT Consensus}

\author{
	Feifan Wang\inst{1} \and
	Jingfan Yu \inst{2} \and
	Zhixuan Fang\inst{1,2}\thanks{Corresponding author (zfang@mail.tsinghua.edu.cn)}
}
\institute{
	Tsinghua University, Beijing, China \and
	Shanghai Qi Zhi Institute, Shanghai, China\\
	\email{\{wff25, yujf20\}@mails.tsinghua.edu.cn, zfang@mail.tsinghua.edu.cn}
}

\authorrunning{F. Wang et al.}

\begin{document}

\maketitle

\begin{abstract}
Proof-of-Stake (PoS) Byzantine fault-tolerant (BFT) consensus has become a common paradigm for permissionless blockchains, where stakeholders participate in committee-based BFT consensus according to their stake. BFT protocols typically assume a sufficient fraction of honest replicas. In permissionless systems, however, participants are often rational and seek to maximize their own utilities. Since consensus participation incurs costs, rational replicas may deviate from the protocol without appropriate incentives. This raises the question of how to establish formal incentive guarantees for PoS-BFT consensus while preserving safety and liveness in the presence of both rational and Byzantine replicas.

\setlength{\parindent}{1.5em}
We establish a game-theoretic model for PoS-BFT consensus with rational and Byzantine replicas, where utilities account for participation rewards, costs, and penalties. We introduce a belief model to characterize rational replicas' expected utilities under Knightian uncertainty arising in BFT consensus. We then formalize four desired incentive properties: Individual Rationality, Incentive Compatibility, Incentive Security, and Incentive Accuracy. To achieve these properties, we present IC-BFT, a PoS-BFT consensus protocol with integrated incentive mechanisms. Our analysis shows that, under suitable incentive parameters, IC-BFT satisfies all four incentive properties while preserving safety and liveness.
\end{abstract}
\section{Introduction}
\label{s:intro}

Byzantine fault-tolerant (BFT) consensus is a fundamental building block of decentralized systems such as blockchains, enabling replicas to agree on a sequence of values under adversarial conditions. Traditional BFT protocols typically operate in the permissioned setting, where a fixed and known set of replicas forms a committee and executes the protocol~\cite{buchman2018latest,gelashvili2022jolteon,yin2019hotstuff}. However, the pursuit of decentralization in blockchain systems has motivated the permissionless setting, where participation in consensus is open to anyone. To support permissionless participation while retaining the guarantees of BFT consensus, many modern blockchains adopt the Proof-of-Stake BFT (PoS-BFT) consensus paradigm~\cite{baudet2019state,blackshear2024sui,buterin2017casper,kwon2019cosmos}. In PoS blockchains, stake represents participants' holdings of the native cryptocurrency and serves as a scarce resource to resist Sybil attacks. At a high level, PoS-BFT consensus periodically selects and reconfigures a committee according to stake holdings, with the committee executing a permissioned BFT protocol within each epoch~\cite{komatovic2025permissioned,lewis2023permissionless}.

Traditional BFT protocols typically assume a supermajority of honest replicas that follow the protocol, while the remaining Byzantine replicas may behave arbitrarily. In PoS-BFT consensus, however, assuming that all non-Byzantine replicas follow the protocol is less natural. Participants in permissionless systems are often independent and rational, seeking to maximize their own utilities. Since consensus participation incurs computation and communication costs (e.g., signature verification and message sending), rational replicas may deviate from the protocol or decline to participate without appropriate incentives. These strategic considerations introduce an additional challenge beyond Byzantine behavior. Therefore, both rational and Byzantine replicas need to be considered in protocol design and analysis~\cite{amoussou2024committee,halaburda2021economic,mcmenamin2021achieving}.

To preserve safety and liveness when non-Byzantine replicas are rational, the protocol needs an appropriate incentive mechanism. In PoS-BFT consensus, such a mechanism uses stake-based rewards and penalties to encourage honest participation~\cite{buterin2020incentives,fooladgar2020incentive}. Without appropriate incentives, rational replicas may benefit from strategic deviations such as free-riding, and the honest strategy profile may not constitute a Nash equilibrium~\cite{chaidos2023blockchain,reynouard2024bar}. Such deviations may stall consensus or even lead to consistency violations. Moreover, since rewards and penalties alter stake distribution and thus affect future committee selection and voting power, the incentive mechanism must also prevent the Byzantine stake share from exceeding the security threshold (typically $1/3$)~\cite{mcmenamin2021achieving}.

However, fine-grained game-theoretic analyses that jointly consider PoS-BFT protocol execution and its incentive mechanism remain limited. Some works model BFT consensus as simplified games, accounting for participation costs and incentives while abstracting away protocol execution details~\cite{amoussou2020rational,chaidos2023blockchain}. Others establish incentive guarantees for concrete BFT protocols but primarily focus on permissioned setting and offer limited modeling of participation costs and committee reconfiguration~\cite{mcmenamin2021achieving,srivastava2024towards}. \emph{We address this gap by establishing a formal game-theoretic model for PoS-BFT consensus and jointly designing and analyzing a protocol with integrated incentive mechanisms.}

\subsection{Our Contribution}

We first establish a formal game-theoretic model for PoS-BFT consensus (\Cref{s:model}). Building on the consensus model, we represent protocol execution as an \emph{extensive-form Bayesian game} with \emph{rational} and \emph{Byzantine} replicas as players. Each replica's utility accounts for rewards and penalties determined by the incentive mechanism, as well as participation costs, including message sending, signature verification, and transaction verification. To characterize rational replicas' expected utilities under Knightian uncertainty arising from unpredictable Byzantine strategies and unknown network conditions~\cite{abraham2011distributed,halaburda2021economic}, we introduce a belief model termed the \emph{POC belief}.

We further formalize four incentive properties for PoS-BFT consensus (\Cref{s:incentive}), capturing basic requirements for its incentive mechanism. Specifically, \emph{Individual Rationality} requires that rational replicas obtain positive expected utility when honestly executing the protocol, providing an incentive to join the committee. \emph{Incentive Compatibility} requires that no rational replica benefit from a unilateral deviation when all other rational replicas follow the protocol, ensuring that the honest strategy profile constitutes an equilibrium. \emph{Incentive Security} prevents Byzantine replicas from obtaining a disproportionate share of stake increments through the incentive mechanism, providing a necessary condition for preserving the security threshold. \emph{Incentive Accuracy} requires that replicas making no contribution to consensus receive no rewards, preventing free-riding.

To achieve these incentive properties, we present IC-BFT, a PoS-BFT consensus protocol with integrated incentive mechanisms (\Cref{s:protocol}). IC-BFT builds on the HotStuff-style paradigm~\cite{malkhi2023hotstuff,yin2019hotstuff}, incorporating incentives and committee reconfiguration into protocol design. The protocol uses quorum certificates (QCs) in the form of aggregate signatures with signer lists as verifiable evidence for participation rewards. This evidence is recorded in committed blocks to ensure consistent reward settlement. Leaders responsible for collecting signatures receive additional rewards that grow linearly with QC size, incentivizing them to collect signatures beyond the quorum threshold while preserving Incentive Security under an appropriate reward coefficient. The protocol also uses signatures on invalid content as Proof-of-Fault evidence and penalizes the corresponding signers through slashing. In addition, IC-BFT introduces specific reward, penalty, and verification rules to address incentive issues arising from committee reconfiguration and incentive settlement.

We provide a theoretical analysis of IC-BFT (\Cref{s:analysis}). From the consensus perspective, we establish its safety and liveness under the honest strategy profile and analyze its efficiency. From the game-theoretic perspective, we prove that IC-BFT satisfies all incentive properties under suitable incentive parameters. Several design principles underlying IC-BFT are not protocol-specific and can be viewed as formalizations and extensions of practical mechanisms~\cite{baudet2019state,edgington2023upgrading,kwon2019cosmos}.
\section{Related Work}
\label{s:rw}

\noindent\textbf{PoS-BFT Consensus and Incentive Mechanisms.}
\cite{lewis2023permissionless} formally defines the quasi-permissionless setting for PoS-BFT consensus and proposes PoS-HotStuff, which adapts HotStuff~\cite{yin2019hotstuff} to this setting. \cite{budish2024economic} proposes PoST, a PoS adaptation of Tendermint~\cite{buchman2018latest}, and studies economic security through slashing. \cite{komatovic2025permissioned} provides a general method for constructing PoS-BFT protocols from permissioned BFT protocols. Practical systems such as Ethereum~\cite{buterin2017casper}, Algorand~\cite{gilad2017algorand}, Libra~\cite{baudet2019state}, Cosmos~\cite{kwon2019cosmos}, and Sui~\cite{blackshear2024sui} also adopt PoS-BFT consensus to support permissionless participation and finality.

Practical PoS-BFT systems typically include incentive mechanisms such as proposer and voter rewards, slashing for misbehavior, and inactivity penalties~\cite{baudet2019state,edgington2023upgrading,buterin2017casper,kwon2019cosmos}. Some designs distribute rewards to all replicas in proportion to their stake~\cite{gilad2017algorand}. These incentive mechanisms provide foundations for our work. Our focus is on formal incentive guarantees that jointly account for participation costs, protocol execution, and committee reconfiguration.

\vspace{0.5em}
\noindent\textbf{Consensus with Rational Participants.}
A line of work considers rational participants' strategic behavior in consensus protocols. The representative BAR framework classifies participants into Byzantine, Altruistic, and Rational types, and studies incentive compatibility in BFT protocols~\cite{aiyer2005bar,clement2008bar}. Subsequent works study rational participants under different fault, network, and utility models. \cite{halpern2016rational} considers binary consensus under crash failures and synchronous networks. \cite{bei2012distributed} also considers crash failures, focusing on how to tolerate collusion among rational participants. TRAP~\cite{ranchal2022trap} introduces a baiting mechanism to incentivize rational players to reveal Byzantine behavior. \cite{srivastava2024towards} identifies limitations of baiting-based equilibria and proposes the pRFT protocol to achieve DSIC. \cite{groce2012byzantine} studies Byzantine Agreement against only rational adversaries. Tenderstake~\cite{mcmenamin2021achieving} considers rational and Byzantine players and establishes properties similar to Incentive Compatibility and Incentive Security. However, its analysis does not explicitly account for participation costs or committee reconfiguration.

\vspace{0.5em}
\noindent\textbf{Game-Theoretic Analyses of BFT Consensus.}
Game-theoretic approaches have been applied to study blockchain incentives at both the transaction level~\cite{bahrani2024transaction,chen2022tips,chen2026transaction} and the consensus level. \cite{buterin2020incentives} analyzes Ethereum Casper's incentive mechanism and discusses its liveness, safety, and incentive compatibility guarantees under the synchrony assumption. \cite{fooladgar2020incentive} analyzes incentive compatibility issues in Algorand's initial reward mechanism and designs a role-based reward mechanism to achieve Nash incentive compatibility. \cite{halaburda2021economic} models BFT consensus as an extensive-form Bayesian game with ambiguity-averse rational replicas, which motivates the pessimistic component of our belief model. They study symmetric PBE of a single-view game with no participation costs.

Some works focus on free-riding in consensus participation. \cite{chaidos2023blockchain} models permissionless consensus as participation games among rational players, and analyzes equilibria under different reward rules. \cite{amoussou2024committee} studies the equilibrium strategies of block proposers and voters in the presence of Byzantine adversaries. \cite{reynouard2024bar} analyzes the verifier's dilemma and proposes fines and traps against free-riding. These works consider participation costs, but abstract the consensus protocol to varying degrees. In contrast, we analyze incentives and integrate the incentive mechanism at the concrete protocol level.
\section{Preliminaries and Model}
\label{s:model}

\subsection{Overview of PoS-BFT Consensus}

We consider BFT consensus in blockchain systems. The goal is to maintain a consistent blockchain state among a set of replicas, despite the arbitrary behavior of some Byzantine replicas. To this end, replicas need to agree on a sequence of blocks and execute the client-submitted transactions in these blocks in the same order. A BFT consensus protocol must satisfy the following properties:
\begin{itemize}
\item \textit{Safety.} All non-Byzantine replicas commit the same sequence of transactions.
\item \textit{Liveness.} Valid transactions submitted by clients are eventually included in a block committed by all non-Byzantine replicas.
\end{itemize}

Many existing blockchain systems adopt Proof-of-Stake (PoS) to support decentralized participation while retaining the efficiency of BFT consensus~\cite{buterin2017casper,gilad2017algorand}. Following \cite{komatovic2025permissioned,lewis2023permissionless}, we refer to this paradigm as PoS-BFT consensus. In PoS blockchains, stake represents an on-chain resource held by participants, and its distribution evolves with the blockchain state. Stake determines eligibility for consensus participation and the allocation of voting power in BFT consensus. The system selects a \emph{committee} of replicas according to the stake distribution to execute consensus during a period called an \emph{epoch}. Within an epoch, committee membership and voting power remain fixed. At the end of an epoch, the system selects the next committee according to the updated stake distribution and completes reconfiguration. This process is referred to as \emph{epoch-change}~\cite{baudet2019state,komatovic2025permissioned}.

PoS-BFT protocols typically operate in the quasi-permissionless setting~\cite{lewis2023permissionless}: committee membership is publicly known, and selected replicas are required to remain online during the corresponding epoch. To ensure safety and liveness, these protocols assume that the fraction of voting power controlled by Byzantine replicas remains below a \emph{security threshold}.

\subsection{Consensus Model}

We formalize the PoS-BFT consensus model considered in this paper. The consensus process is divided into consecutive epochs, with $\mathcal C_e$ denoting the committee of epoch $e$. We use $B_e^g$ to denote the genesis block of epoch $e$, which represents the blockchain state before the epoch starts. We assume a sybil-resistant election oracle $\mathcal O$ that selects the committee according to the stake distribution recorded in this state, namely $\mathcal C_e=\mathcal O(B_e^g)$\footnote{In Ethereum, participants stake ETH through the deposit contract to register validators, which are assigned to committees after activation using RANDAO-derived randomness~\cite{edgington2023upgrading}. Our oracle can be viewed as an abstraction of this process.}. Each committee seat is assigned to a stakeholder with probability proportional to its stake. The oracle also generates a random permutation $\pi_e$ of the replicas in $\mathcal C_e$, specifying their round-robin order. A hard-coded genesis block $B_0^g$ is used to initialize consensus.

For notational simplicity, we assume that every committee has the same size $|\mathcal C_e|=n=3f+1$ and that all committee members (replicas) have equal voting power\footnote{In practical PoS-BFT protocols, committee members may have stake-weighted voting power. This can be modeled as a participant controlling multiple equal-weight replicas.}. We use $\mathcal B_e\subseteq\mathcal C_e$ to denote the set of Byzantine replicas in epoch $e$ and assume $|\mathcal B_e|\leq f$, corresponding to the $1/3$ security threshold. We assume a static adversary that controls all Byzantine replicas and cannot change $\mathcal B_e$ once $\mathcal C_e$ is determined by the election oracle.

We adopt the partially synchronous network model~\cite{dwork1988consensus}. Specifically, there exists an unknown \emph{Global Stabilization Time} (GST) and a known upper bound $\Delta$ on network delay, such that any message sent by a replica at time $t$ is guaranteed to arrive at its recipient by time $\max\{\mathrm{GST},t\}+\Delta$. We assume authenticated point-to-point communication channels. The adversary may schedule message deliveries arbitrarily subject to the above network assumptions.

Regarding cryptographic primitives, we assume the availability of a public-key infrastructure (PKI), cryptographic hash functions, and aggregate signatures~\cite{boneh2004short}. We use $\sign{m}{i}$ to denote a message $m$ signed by replica $i$. We assume that the adversary is computationally bounded and cannot break these primitives.

\subsection{Game Model}

We model consensus execution as an \emph{extensive-form Bayesian game}. The set of \emph{players} is defined as $\bigcup_{e\geq 0}\mathcal C_e$, consisting of all replicas that participate in consensus. Each replica is either \emph{rational}, seeking to maximize its own utility, or \emph{Byzantine}, behaving arbitrarily. For each epoch $e$, we use $\mathcal R_e=\mathcal C_e\setminus\mathcal B_e$ to denote the set of rational replicas in committee $\mathcal C_e$. We further use $\mathcal R=\bigcup_{e\geq 0}\mathcal R_e$ and $\mathcal B=\bigcup_{e\geq 0}\mathcal B_e$ to denote the sets of all rational and Byzantine replicas, respectively.

A player's \emph{action} is any behavior it can take during execution. An \emph{information set} represents the history observed by a player before taking an action. A rational replica $i$'s \emph{strategy}, denoted by $\sigma_i$, maps each of its information sets to a probability distribution over available actions. We use $\vec{\sigma}_{-i}$ to denote the strategy profile of all rational replicas other than $i$, and $\vec{\sigma}_{\mathcal R}=(\sigma_i,\vec{\sigma}_{-i})$ to denote the strategy profile of all rational replicas. We use $\vec{\sigma}_{\mathcal B}$ to denote the strategy profile of all Byzantine replicas and $\vec{\sigma}=(\vec{\sigma}_{\mathcal R},\vec{\sigma}_{\mathcal B})$ to denote the overall strategy profile. We call a rational replica \emph{honest} if it follows the protocol and denote its strategy by $\sigma_i^H$. We use $\vec{\sigma}_{\mathcal R}^H$ to denote the honest strategy profile of all rational replicas.

We use $u_i(\vec{\sigma},I_e^\infty)$ to denote replica $i$'s \emph{utility} from executing epoch $e$ under strategy profile $\vec{\sigma}$. Here, $I_e^\infty$ denotes the terminal information set of epoch $e$ at which the stake changes generated by epoch $e$ are eventually determined. We decompose utility into three components: \emph{reward}, \emph{cost}, and \emph{penalty}. Rewards and penalties are determined by the protocol's incentive mechanism and settled in stake, while costs arise from the computational and communication overhead of protocol execution. In this paper, we consider the cost $c_S$ of sending a message, the cost $c_V$ of verifying a signature, and the cost $c_T$ of verifying transactions in a block\footnote{We model these parameters as fixed costs for the corresponding operations, abstracting away fine-grained factors such as message size.}. Our utility model focuses on consensus-level incentives, treating transaction-level incentives associated with transaction fees and MEV as exogenous and handled by transaction fee mechanisms~\cite{bahrani2024transaction}\footnote{We regard incentivizing block proposers to select and include transactions as an orthogonal problem and assume that these incentives are provided externally.}. We also assume that rational replicas have no direct preference for safety or liveness; violations affect their utilities through their effects on incentive settlement. Accordingly, replica $i$'s epoch-level utility is given by
\begin{equation}
u_i(\vec{\sigma}, I_e^\infty)=r_i(\vec{\sigma}, I_e^\infty)-c_i(\vec{\sigma}, I_e^\infty)-p_i(\vec{\sigma}, I_e^\infty).
\end{equation}

Due to Knightian uncertainty~\cite{halaburda2021economic} arising from unpredictable Byzantine strategies and the unknown GST, rational replicas' expected utilities cannot be determined solely by $\vec{\sigma}_{\mathcal R}$. We therefore introduce a belief model called the \textbf{POC belief} to characterize how rational replicas evaluate their expected utilities under these uncertainties. The component $\mathbf{P}$ denotes \emph{pessimism about Byzantine behavior}: each rational replica believes that $|\mathcal B_e|=f$ for every epoch $e$ and that Byzantine replicas choose strategies that minimize its utility\footnote{We adopt this pessimistic assumption following prior works~\cite{aiyer2005bar,clement2008bar,halaburda2021economic}.}. The component $\mathbf{O}$ denotes \emph{optimism about network synchrony}: when evaluating expected utilities, rational replicas regard GST as having already passed, while still considering the worst-case message schedule subject to the delay bound $\Delta$. The component $\mathbf{C}$ denotes \emph{conservative belief updating}: rational replicas initially consider all other replicas equally likely to be Byzantine and update their beliefs only upon observing undeniable evidence of Byzantine behavior. They do not update their beliefs based on observations that could be explained by network asynchrony\footnote{For example, under the rational strategy profile $\vec{\sigma}_{\mathcal R}^H$, if replica $i$ receives an invalid signed message from replica $j$, it identifies $j$ as Byzantine and updates its belief accordingly. If $i$ merely fails to receive a message from $j$, it does not update its belief, since this may be caused by network asynchrony.}. We formalize the resulting expected utility as follows.

\begin{definition}[Expected utility under $\mathbf{POC}$ belief]
Given a rational strategy profile $\vec{\sigma}_{\mathcal R}=(\sigma_i,\vec{\sigma}_{-i})$ and an information set $I_e$ of a rational replica $i$ in epoch $e$, we define its expected utility for epoch $e$ as
\begin{equation}
\bar{u}_i(\vec{\sigma}_{\mathcal R}\mid I_e)=\mathbb{E}_{\mathcal B\sim\mu_C(\cdot\mid I_e):\forall k\in\mathbb N,|\mathcal B_k|=f}\left[\min_{\vec{\sigma}_{\mathcal B}}~\circ\min_{I_e^\infty\in\mathcal I_e^{\Delta}(I_e,\vec{\sigma}_{\mathcal R},\vec{\sigma}_{\mathcal B})}\circ~ u_i((\vec{\sigma}_{\mathcal R},\vec{\sigma}_{\mathcal B}),I_e^\infty)\right]
\end{equation}
where $\mu_C(\cdot\mid I_e)$ denotes replica $i$'s posterior distribution over $\mathcal B$ given $I_e$, updated according to the conservative belief updating rule. The set $\mathcal I_e^{\Delta}(I_e,\vec{\sigma}_{\mathcal R},\vec{\sigma}_{\mathcal B})$ denotes all terminal information sets of epoch $e$ reachable from $I_e$ under strategy profile $(\vec{\sigma}_{\mathcal R},\vec{\sigma}_{\mathcal B})$ in a synchronous network with message delays bounded by $\Delta$.
\end{definition}

In particular, we use $I_e^0$ to denote a rational replica's initial information set before it begins executing epoch $e$. Accordingly, we use $\bar{u}_i(\vec{\sigma}_{\mathcal R}\mid I_e^0)$ to represent replica $i$'s ex-ante expected utility for epoch $e$ under strategy profile $\vec{\sigma}_{\mathcal R}$.
\section{Incentive Properties and Mechanism Design}
\label{s:incentive}

\subsection{Desired Incentive Properties}

We first formalize four incentive properties that capture basic requirements for incentive mechanisms in PoS-BFT consensus. Our goal is to design a PoS-BFT protocol with integrated incentive mechanisms that satisfies these properties while preserving safety and liveness.

First, the incentive mechanism should ensure that rational replicas benefit from joining the committee and participating in consensus. Since participation incurs costs and rational replicas can choose whether to participate by transferring their stake, the benefits of honest participation should outweigh these costs. We introduce \emph{Individual Rationality}, which requires that each rational replica obtain positive expected utility when all rational replicas follow the protocol. This provides a basic participation incentive for rational replicas.

\begin{definition}[Individual Rationality]
A PoS-BFT protocol satisfies Individual Rationality under the POC belief if, for any epoch $e$ and any rational replica $i \in \mathcal{R}_e$,
\begin{equation}
\bar{u}_i((\sigma_i^{H}, \vs{-i}^H) \mid I_e^0) > 0
\end{equation}
\end{definition}

Second, the incentive mechanism should align rational replicas' utility maximizing behavior with honest protocol execution. Even when participation yields positive utility, rational replicas may benefit from deviations that save execution costs, such as omitting required messages or verification, potentially undermining safety and liveness. We introduce \emph{Incentive Compatibility}, which requires that no rational replica obtain higher expected utility through unilateral deviation when all other rational replicas follow the protocol. Thus, the honest strategy profile constitutes an ex-ante \emph{Bayesian Nash equilibrium} under the POC belief.

\begin{definition}[Incentive Compatibility]
A PoS-BFT protocol satisfies Incentive Compatibility under the POC belief if, for any epoch $e$, any rational replica $i \in \mathcal{R}_e$, and any alternative strategy $\sigma_i'$,
\begin{equation}
\bar{u}_i((\sigma_i^H, \vs{-i}^H)\mid I_e^0) \ge \bar{u}_i((\sigma_i', \vs{-i}^H)\mid I_e^0)
\end{equation}
\end{definition}

Third, the incentive mechanism should preserve system security. Since incentive settlement alters stake holdings and affects future committee selection, we need to prevent Byzantine replicas from obtaining a disproportionate share of rewards, which could eventually threaten the $1/3$ security threshold. We introduce \emph{Incentive Security}, which requires that, in post-GST epochs when all rational replicas follow the protocol, the share of rewards obtained by Byzantine replicas does not exceed their committee share\footnote{We do not require this property during asynchrony because the network may prevent honest replicas from receiving rewards, making this property and Incentive Accuracy difficult to simultaneously guarantee, as discussed in~\cite{amoussou2019fairness}.}. Incentive Security can be viewed as a necessary condition for preserving the security threshold.

\begin{definition}[Incentive Security]
A PoS-BFT protocol satisfies Incentive Security if, for any epoch $e$ starting after GST, any set of Byzantine replicas $\mathcal{B}_e \subseteq \mathcal{C}_e$ with $|\mathcal{B}_e|=t \le f$, and any Byzantine strategy profile $\vec{\sigma}_{\mathcal{B}}$,
\begin{equation}
\frac{\sum_{i\in\mathcal B_e}r_i((\vs{\mathcal R}^H,\vs{\mathcal B}),I_e^\infty)}
{\sum_{i\in\mathcal C_e}r_i((\vs{\mathcal R}^H,\vs{\mathcal B}),I_e^\infty)}
\leq \frac{t}{3f+1}
\end{equation}
\end{definition}

Fourth, the incentive mechanism should ensure that rewards are tied to contribution in consensus. Unconditional reward allocation, such as distributing rewards uniformly among all replicas~\cite{liao2023irs}, may cause free-riding by allowing replicas to receive rewards without participating. Let $\sigma_i^\bot$ denote the \emph{crash strategy}, under which replica $i$ sends no messages. We introduce \emph{Incentive Accuracy} to capture a basic requirement that crashed replicas cannot obtain reward.

\begin{definition}[Incentive Accuracy]
A PoS-BFT protocol satisfies Incentive Accuracy if, for any epoch $e$, any replica $i\in\mathcal C_e$, and any strategy profile $\vs{\mathcal C\setminus\{i\}}$ of all replicas other than $i$,
\begin{equation}
r_i((\sigma_i^\bot,\vs{\mathcal C\setminus\{i\}}),I_e^\infty)=0
\end{equation}
\end{definition}

\subsection{Basic Components of the Incentive Mechanism}
\label{ss:component}

We outline the main components of our incentive mechanism and the intuition behind their design. \Cref{s:protocol} specifies these components as part of the protocol.

\vspace{0.5em}
\noindent\textbf{Component \#1: QC-Based Participation Reward.}
To incentivize replicas to verify and send protocol-required messages, we use quorum certificates (QCs) in the form of aggregate signatures as evidence for participation rewards. Specifically, a QC aggregates replicas' signatures on the same content and identifies the signers through a member list. QCs are included in blocks so that the evidence for reward allocation is committed through consensus. At settlement, the protocol distributes rewards to the signers identified in the committed QCs. This ties rewards to recorded participation and ensures consistent and verifiable reward allocation.

\vspace{0.5em}
\noindent\textbf{Component \#2: Linearly Scaled Leader Reward for QCs.}
Since a QC is valid once it contains at least $2f+1$ signatures~\cite{yin2019hotstuff}, a rational leader may stop verifying and including additional signatures after reaching this threshold to save verification costs. This can leave some honest replicas unrewarded despite their participation, undermining the incentive guarantees. We therefore reward the leader for including signatures beyond the quorum threshold: for a QC of size $s$, each signer receives a base reward $r$, while the leader receives an additional reward $\beta(s-2f-1)r$. This reward grows linearly with the QC size, incentivizing the leader to verify and include additional valid signatures so that the corresponding signers also receive rewards. The linear coefficient $\beta$ must be chosen carefully to preserve Incentive Security, since Byzantine replicas may manipulate QC sizes to obtain a disproportionate share of rewards (see the discussion in \Cref{thm:IS}).

\vspace{0.5em}
\noindent\textbf{Component \#3: Proof-of-Fault and Slashing.}
To deter rational replicas from signing without verification to save costs, we introduce a slashing mechanism~\cite{buterin2017casper}. A signature on invalid content constitutes a \emph{Proof-of-Fault} (PoF), providing verifiable evidence of the signer's misbehavior. Replicas can submit PoFs as transactions for inclusion in subsequent blocks. Once a PoF transaction is committed, the protocol penalizes the faulty signer by deducting its deposit and revoking its rewards. We require deposits to remain locked long enough to ensure that penalties can be settled.

\vspace{0.5em}
\noindent\textbf{Component \#4: Incentives for Epoch Change.}
Epoch changes involve committee reconfiguration and incentive settlement, raising additional incentive issues. To preserve Incentive Security, we limit the number of reward-eligible QCs in each epoch, preventing Byzantine replicas from obtaining additional opportunities to influence reward allocation. Moreover, rational replicas must be incentivized to terminate the current epoch and start the next, even after QC-based rewards become unavailable. We introduce additional rewards, penalties, and verification requirements to incentivize participation throughout the epoch-change process.
\section{The IC-BFT Protocol}
\label{s:protocol}

This section presents IC-BFT, a PoS-BFT consensus protocol with integrated incentive mechanism. IC-BFT builds on the HotStuff-style paradigm~\cite{buchman2018latest,gelashvili2022jolteon,malkhi2023hotstuff,yin2019hotstuff}, extending it with committee reconfiguration and incentive settlement. We explain the protocol details in \Cref{ss:view_protocol,ss:epoch_change,ss:incentive_rule}. The complete protocol specification is deferred to \Cref{app:protocol} (\Cref{protocol_view,epoch_change,protocol_validity,protocol_reward}).

\vspace{0.5em}
\noindent\textbf{Protocol Overview.}
The execution of IC-BFT is divided into consecutive \textit{epochs} numbered from $0$. Each epoch $e$ is executed by a committee $\mathcal C_e=\mathcal O(B_e^g)$, where $B_e^g$ is the \textit{genesis block} of epoch $e$\footnote{The genesis block $B_0^g$ of epoch $0$ is hard-coded into the protocol.}. Each epoch is further divided into a sequence of \textit{views} numbered from $1$. Each view $v$ has a unique leader $L_v$ determined by the round-robin order $\pi_e$. In each view, replicas execute the view protocol specified in \Cref{protocol_view} and attempt to commit the block proposed by the leader.

Each epoch lasts for at least $n$ views. Once a replica directly commits a block with view number at least $n$, it stops the view protocol and proceeds to the epoch-change protocol specified in \Cref{epoch_change}, which terminates the current epoch, determines the genesis block and starts the next epoch. Rewards and penalties generated in epoch $e$ are settled after epoch $e+1$ terminates, according to the incentive settlement protocols specified in \Cref{protocol_reward}.

\vspace{0.5em}
\noindent\textbf{Blocks.}
In epoch $e$, replicas maintain a block tree rooted at the genesis block $B_e^g$. A block has the form $B=\tuple{e,v,pQC,cQC,vQC_C,vQC_P,T,T_f,eQC,sQC}$, where $e$ and $v$ are the epoch and view numbers; $pQC$, $cQC$, $vQC_C$, and $vQC_P$ are certificates used in the view protocol; $eQC$ and $sQC$ are used for epoch-change; $T$ is a batch of transactions; and $T_f$ is a PoF transaction. Fields that are not applicable to a particular block may be set to $\bot$.

A block specifies its parent through the $pQC$ it carries. Specifically, if the $pQC$ carried by block $B$ certifies block $B'$, then $B'$ is called the parent block of $B$. If $B'$ is an ancestor of $B$, then $B$ is said to extend $B'$. A sequence of blocks rooted at $B_e^g$ forms a branch, and a block's height is defined as its position on that branch. Two blocks are conflicting if neither is an ancestor of the other. We use $B.x$ to denote field $x$ of block $B$.

\vspace{0.5em}
\noindent\textbf{Quorum Certificates.}
A \textit{quorum certificate} (QC) is an aggregate signature from at least $2f+1$ distinct replicas on the same content, together with a member list identifying its signers\footnote{The $vQC_P$ and $vQC_C$ are exceptions: they aggregate signatures over different contents, have disjoint signer sets, and contain at least $2f+1$ signatures in total.}. We use phase-specific names for QCs, such as $pQC$ and $cQC$ for the prepare and commit phases (see \Cref{ss:view_protocol,ss:epoch_change} for details). For a QC certifying a block, $QC.view$ denotes the block's view and $QC.size$ the number of signers. When comparing QCs across epochs, we order them lexicographically by their epoch and view numbers

In the view protocol, if a replica receives a valid $cQC$ certifying block $B$ during the commit phase, then $B$ is \textit{directly committed} by the replica. When $B$ is directly committed, all of its uncommitted ancestors on the same branch are \textit{indirectly committed}. Transactions in both directly and indirectly committed blocks are considered finalized.

\subsection{View Protocol}
\label{ss:view_protocol}

Each view lasts $12\Delta$ and consists of the \emph{enter}, \emph{propose}, \emph{prepare}, \emph{commit}, and \emph{end} phases. During epoch $e$, each replica $i\in\mathcal C_e$ maintains the current view number $v$ and four local quorum certificates $pQC^i$, $cQC^i$, $eQC^i$, and $sQC^i$. Specifically, $pQC^i$ and $cQC^i$ are the highest-view prepare and commit QCs received by $i$, respectively, while $eQC^i$ and $sQC^i$ are the end and start QCs used for epoch-change (explained in \Cref{ss:epoch_change}).

\vspace{0.5em}
\noindent\textbf{Enter and Propose.}
Upon entering view $v$, replica $i$ starts a $12\Delta$ timer and sends a $newview$ message carrying its local $pQC^i$ and $cQC^i$ to leader $L_v$. If $pQC^i$ and $cQC^i$ certify the same block, it sends $\tuple{\sign{newview_C,e,v}{i},pQC^i,cQC^i}$; otherwise, it sends $\tuple{\sign{newview_P,e,v}{i},pQC^i,\bot}$. This distinction is used for reward allocation. A $newview$ message is valid if its signature and all nonempty QCs are valid.

The leader $L_v$ waits until its timer reaches $4\Delta$. If it has received at least $2f+1$ valid $newview$ messages from distinct replicas by then, it aggregates the valid $newview_C$ and $newview_P$ signatures into $vQC_C$ and $vQC_P$, respectively. It updates its local QCs to the highest corresponding QCs received. It then selects $pQC=pQC^{L_v}$ and a matching $cQC$ (or $\bot$ if none exists), a batch of valid transactions $T$, and at most one valid PoF transaction $T_f$, and broadcasts a block $B=\tuple{e,v,pQC,cQC,vQC_C,vQC_P,T,T_f,eQC^{L_v},sQC^{L_v}}$ to $\mathcal C_e$. The carried $eQC$ and $sQC$ prove that the epoch has started correctly. Each block contains at most one PoF transaction to limit block size and verification cost.

\vspace{0.5em}
\noindent\textbf{Prepare.}
If replica $i$ receives a block $B$ from $L_v$ before its timer reaches $8\Delta$, it verifies the validity of block $B$. Specifically, the signer sets of $B.vQC_C$ and $B.vQC_P$ must be disjoint and contain at least $2f+1$ signatures in total, and $B.pQC.view$ must be no lower than $pQC^i.view$. If $B.pQC.view=cQC^i.view$, then $B$ must carry a $cQC$ with $B.cQC.view=B.pQC.view$\footnote{In fact, the check on $pQC$ corresponds to the safety rule in HotStuff~\cite{yin2019hotstuff}. The check on $cQC$ is not required for safety, but is used to ensure the incentive settlement.}. All carried certificates and transactions (including the PoF transaction) must also be valid. If these checks pass, $i$ sends a prepare vote $\sign{vote_P,B}{i}$ to $L_v$.

The leader $L_v$ waits until its timer reaches $6\Delta$. If it has received at least $2f+1$ valid $vote_P$ messages by then, it aggregates all valid $vote_P$ messages into a prepare QC $pQC$, updates local $pQC$, and broadcasts $\tuple{prepare,pQC^{L_v}}$ to $\mathcal C_e$.

\vspace{0.5em}
\noindent\textbf{Commit and End.}
If replica $i$ receives a valid $\tuple{prepare,pQC}$ message before its timer reaches $10\Delta$, it updates $pQC^i$ and sends a commit vote $\sign{vote_C,pQC}{i}$ to $L_v$. The leader $L_v$ waits until its timer reaches $8\Delta$. If it has received at least $2f+1$ valid $vote_C$ messages by then, it aggregates all valid $vote_C$ messages into a commit QC $cQC$, updates its local $cQC$, and broadcasts $\tuple{commit,cQC^{L_v}}$ to $\mathcal C_e$. If replica $i$ receives a valid $\tuple{commit,cQC}$ message before its timer reaches $12\Delta$ and has sent $vote_C$ in this view, it updates $cQC^i$ and directly commits the block certified by $cQC$. When the timer reaches $12\Delta$, $i$ enters view $v+1$ unless view synchronization is triggered.

During any phase, if $i$ receives a provably invalid message from replica $j$, it ignores $j$ in subsequent execution. If the message contains an undeniable signature on invalid content, $i$ records it as a PoF transaction and submits it to $\mathcal C_{e+1}$ during epoch $e+1$ as evidence for slashing.

\vspace{0.5em}
\noindent\textbf{Epoch-Ending Blocks.}
Since the block in view $n$ may fail to be directly committed, replicas need to continue executing subsequent views until they commit a block with view number at least $n$. For any view $v>n$, the leader includes no transactions in the proposed block. These blocks are used to terminate the epoch and may carry QCs for incentive settlement. Since they contain no transactions, committing additional such blocks does not change the blockchain state or the stake distribution used to elect the next committee (similar treatments are adopted in \cite{lewis2023permissionless} and \cite{baudet2019state}).

\vspace{0.5em}
\noindent\textbf{View Synchronization.}
Before GST, network asynchrony may prevent replicas from remaining in the same view long enough to make progress. To ensure liveness, IC-BFT adopts a Bracha-style view synchronization mechanism~\cite{gelashvili2022jolteon,naor2021cogsworth}. If replica $i$ fails to directly commit a block in view $v$ and has observed $f+1$ failed views with distinct leaders in the current epoch, it broadcasts $\tuple{sync,e,v+1}$ instead of directly entering the next view. Upon receiving $f+1$ $sync$ messages for view $v^*\ge v$ or higher, $i$ advances its synchronization target to $v^*$ and broadcasts a corresponding $sync$ message if it has not already done so. Upon receiving $2f+1$ $sync$ messages for view $v^*\ge v$ or higher, $i$ enters view $v^*$ if it has not already entered that or a higher view (see \Cref{protocol_view} for a formal description). Since at most $f$ leaders are Byzantine, Byzantine replicas alone cannot trigger view synchronization after GST, which is important for the incentive analysis.

\subsection{Epoch-change Protocol}
\label{ss:epoch_change}

As described in \Cref{ss:view_protocol}, replicas in $\mathcal C_e$ continue executing the view protocol until obtaining a valid $cQC$ of epoch $e$ with $cQC.view\ge n$. We use $B^*$ to denote the first block with view number at least $n$ on the branch certified by this $cQC$. By the commit rule, $B^*$ has also been committed. The protocol uses $B^*$ as the genesis block of epoch $e+1$ and determines the next committee as $\mathcal C_{e+1}=\mathcal O(B^*)$.

\vspace{0.5em}
\noindent\textbf{Ending the Epoch.}
When replica $i\in\mathcal C_e$ obtains a valid $cQC$ with $cQC.view\ge n$, it updates $pQC^i$ and $cQC^i$, stops executing the view protocol, and broadcasts $\tuple{\sign{end,e}{i},pQC^i,cQC^i,B^*}$ to $\mathcal C_e$, where $B^*$ is the first committed block with view number at least $n$. An $end$ message is valid if its signature and carried $cQC$ are valid and $cQC.view\ge n$. After receiving $2f+1$ valid $end$ messages, $i$ aggregates their signatures into an end QC $eQC^i$. By the commit rule, all valid $end$ messages identify the same $B^*$. Replica $i$ then computes $\mathcal C_{e+1}=\mathcal O(B^*)$ and sends $\tuple{\sign{start,e+1,j}{i},eQC^i,pQC^i,cQC^i,B^*}$ to each replica $j\in\mathcal C_{e+1}$. Recipient-specific $start$ messages require each replica in $\mathcal C_{e+1}$ to form its own $sQC$, which is important for Incentive Compatibility.

\vspace{0.5em}
\noindent\textbf{Starting the Epoch.}
To start epoch $e+1$, replica $i\in\mathcal C_{e+1}$ collects valid $start$ messages from $\mathcal C_e$. A $start$ message is valid if its signature, $eQC$, and $cQC$ are valid, with $cQC.view\ge n$ and a consistent $B^*$. After receiving $2f+1$ valid $start$ messages, $i$ sets $B^*$ as the genesis block, computes $\mathcal C_{e+1}=\mathcal O(B^*)$, and sets $pQC^i$ and $cQC^i$ to the corresponding certificates carried by any valid $start$ message. It sets $eQC^i$ to a valid $eQC$, aggregates the $\sign{start,e+1,i}{*}$ signatures into a start QC $sQC^i$, and enters the first view of epoch $e+1$. When later acting as leader, $i$ includes $eQC^i$ and $sQC^i$ in its block to prove that the epoch was started correctly; other replicas accept the block only if both certificates are valid.

\subsection{Incentive Settlement Protocol}
\label{ss:incentive_rule}

The incentive mechanism rewards and penalizes replicas by adjusting their stake based on the on-chain evidence. Rewards and penalties generated in epoch $e$ are settled after epoch $e+1$ ends, since some evidence may only be recorded during epoch $e+1$. To enforce penalties, each replica must provide a deposit $d$ before joining the committee, which remains locked until settlement completes.

We define the following parameters used in the incentive mechanism. Let $r_V$ denote the reward for a $newview$ message included in $vQC_C$ or $vQC_P$; $r_P$ and $r_C$ the rewards for $vote_P$ and $vote_C$ included in $pQC$ and $cQC$, respectively; $r_B$ the additional reward for a directly committed block; $r_E$ the epoch-ending reward; $p_L$ the penalty on a leader that fails to commit a block during the epoch-ending phase; and $\beta$ the leader's linear QC-reward coefficient.

As shown in \Cref{protocol_reward}, incentive settlement for epoch $e$ uses only the evidence recorded on the branch $\vec{B}$ from the first committed block of epoch $e$ to the last committed block of epoch $e+1$ whose view number is at most $n$, which is uniquely determined once epoch $e+1$ terminates.

\vspace{0.5em}
\noindent\textbf{QC-based Rewards.}
The protocol rewards QCs with view numbers at most $n$, so each leader has only one opportunity to affect QC-based reward allocation, which is important for Incentive Security. For each committed reward-eligible block $B$, every signer in $B.vQC_C\cup B.vQC_P$ receives $r_V$, while the leader receives an additional reward $\beta(B.vQC_C.size+B.vQC_P.size-2f-1)r_V$. This incentivizes replicas to send $newview$ messages and leaders to include valid ones.

Prepare and commit rewards are settled using the $pQC$ and $cQC$ carried by the successor block, since these certificates are formed only after the certified block is constructed. Each signer receives $r_P$ or $r_C$, respectively, while the corresponding leader receives an additional linear reward with coefficient $\beta$. If the successor block $B$ carrying a $cQC$ satisfies $B.vQC_P.size\le f$, every leader of a committed block in epoch $e$ receives an additional reward $r_B$. This incentivizes the leader to broadcast its $cQC$: otherwise, replicas that miss it may send $newview_P$ in the next view, allowing Byzantine replicas to prevent $r_B$ from being settled. Restricting $r_B$ to leaders of committed blocks also prevents inactive replicas from receiving it, which is important for Incentive Accuracy.

\vspace{0.5em}
\noindent\textbf{Epoch-ending Incentives and Slashing.}
For views $v>n$ with no QC reward, the protocol imposes a penalty $p_L$ on a leader that fails to directly commit a block before the epoch ends. This incentivizes replicas to continue participating until an epoch-ending block is committed. Additionally, leaders of committed blocks in epoch $e$ receive $r_E$, which incentivizes replicas to complete the epoch-change.

Misbehavior in epoch $e$ is slashed according to PoF transactions committed in epoch $e+1$, allowing sufficient time for the corresponding evidence to be submitted and committed. A slashed replica loses its deposit $d$ and all rewards obtained in epoch $e$, while slashed deposits are evenly distributed among unslashed leaders of committed blocks in epochs $e$ and $e+1$. This incentivizes replicas to verify before signing and to submit PoF transactions.
\section{Analysis of IC-BFT}
\label{s:analysis}

We first establish the safety, liveness, and efficiency guarantees under the honest-strategy assumption. We then prove that IC-BFT satisfies the desired incentive properties under suitable incentive parameters. Supporting lemmas and detailed proofs are provided in \Cref{app:proofs}.

\vspace{0.5em}
\noindent\textbf{Safety, Liveness and Efficiency.}
The safety and liveness arguments largely follow the HotStuff-style analysis~\cite{yin2019hotstuff}. Additional arguments are needed to establish consistency across epoch changes and to show that epochs started before GST eventually recover progress after GST. The full proofs are deferred to \Cref{app:consensus-proofs}.

In post-GST epochs, a view with an honest leader commits a block within $O(\Delta)$ time, while an epoch (including settlement of the previous epoch) completes within $O(n\Delta)$ time. IC-BFT sacrifices HotStuff's responsiveness\footnote{Responsiveness means that the protocol proceeds with latency $O(\delta)$, where $\delta\le\Delta$ is the actual network delay.} to ensure that honest replicas can obtain their rewards during synchronous periods, reflecting a trade-off between efficiency and incentive guarantees. 

For communication complexity, we adopt the authenticator complexity measure used in HotStuff, which counts the total number of signatures sent and verified by all replicas. In IC-BFT, each view has $O(n)$ authenticator complexity, while the epoch-change incurs $O(n^2)$. Since each post-GST epoch contains $\Theta(n)$ views, the amortized authenticator complexity remains $O(n)$ per view.

\vspace{0.5em}
\noindent\textbf{Individual Rationality.}
We first establish lower and upper bounds on the expected reward and cost, respectively, of a rational replica that honestly participates in an epoch. Their difference gives a sufficient condition for Individual Rationality. The proof of the following theorem is provided in \Cref{app:ir-proofs}.

\begin{restatable}{theorem}{IR}
\label{thm:IR}
IC-BFT satisfies Individual Rationality if $(2f+1)(r_V+r_P+r_C+r_B)+r_E>(36f+1)c_S+(70f+3)c_V+(3f+1)c_T$.
\end{restatable}

\noindent\textbf{Incentive Compatibility.}
We prove Incentive Compatibility by classifying the information sets of a rational replica according to its role and the protocol phase. For each class of information sets, we analyze possible deviations and compare the expected utilities of following the prescribed behavior and deviating, accounting for their effects on subsequent protocol execution and incentive settlement. Combining these comparisons yields sufficient incentive conditions for the honest strategy profile to constitute an equilibrium. The detailed case analysis is provided in \Cref{app:ic-proofs}.

\begin{restatable}{theorem}{IC}
\label{thm:IC}
IC-BFT satisfies Incentive Compatibility if:
\[
\hspace*{-1.5em}
\left\{
\begin{aligned}
& r_C > (2f+1)(3c_S+4nc_V)\\
& r_P > (2f+1)(3c_S+4nc_V+c_T)\\
& r_V > 3c_S+(2f+1)c_V+r_B\\
& r_B > 5f(c_S+c_V)\\
& r_E > (2f+1)[9c_S+(n+15)c_V]\\
& p_L > (2f+1)(6fc_S+12fc_V)\\
& d   > (2f+1)c_T+p_L
\end{aligned}
\right.
\]
\end{restatable}

\noindent\textbf{Remark.}
The conditions above are conservative and intended to establish the feasibility of Incentive Compatibility rather than provide tight bounds. An open question is whether there exists a protocol-independent lower bound on the total reward budget required to achieve the desired incentive guarantees.

\vspace{0.5em}
\noindent\textbf{Incentive Security.}
We first consider the $\beta$-dependent QC rewards $r_V$, $r_P$, and $r_C$. Our analysis shows that, in any post-GST epoch with $t\le f$ Byzantine replicas and all rational replicas following the honest strategy, choosing $\beta\in[1,2]$ ensures that Byzantine replicas' share of each type of QC-based reward over the epoch does not exceed $\frac{t}{3f+1}$. The remaining rewards are allocated only to leaders of committed blocks and satisfy the same bound directly. This yields the following theorem, whose proof is provided in \Cref{app:is-proofs}.

\begin{restatable}{theorem}{IS}
\label{thm:IS}
IC-BFT satisfies Incentive Security if $\beta\in[1,2]$.
\end{restatable}

\noindent\textbf{Incentive Accuracy.}
QC-based rewards $r_V$, $r_P$ and $r_C$ are allocated only to recorded signers, while additional rewards $r_B$, $r_E$, and redistributed slashed deposit $d$ are allocated only to the leaders of committed blocks. Therefore, crashed replicas cannot obtain any reward. We directly obtain the following theorem.

\begin{theorem}
\label{thm:IA}
IC-BFT satisfies Incentive Accuracy.
\end{theorem}

\vspace{0.5em}
\noindent\textbf{Numerical Instantiation.}
To illustrate the scale of the incentive parameters, we set $\beta=1$ and evaluate the boundary values of the sufficient conditions in \Cref{thm:IC}; the resulting rewards also satisfy \Cref{thm:IR}. Based on existing benchmarks of BLS signature verification~\cite{chalkias2024fastcrypto} and transaction execution~\cite{nethermind2025gigagas}, we use reference processing times of $2\,\mathrm{ms}$ per signature/QC verification and $0.2\,\mathrm{s}$ per transaction batch, and conservatively charge each message as a $256\,\mathrm{KB}$ transmission. Using an eight-core hardware configuration~\cite{jayanthi2025hardware} and AWS pricing~\cite{awsResourcePricing}, we charge \$0.932/hour for block processing, one eighth of this rate for BLS verification, and \$0.09/GiB for message transmission, yielding USD-equivalent costs of $c_S\approx2.20\times10^{-5}$, $c_V\approx6.47\times10^{-8}$, and $c_T\approx5.18\times10^{-5}$. For $n=100$, these yield $r_V\approx0.00371$, $r_P\approx0.00962$, $r_C\approx0.00615$, $r_B\approx0.00364$, $r_E\approx0.0137$, $p_L\approx0.293$, and $d\approx0.297$. Summing all rewards funded by the protocol, excluding redistributed deposits, gives the maximum epoch budget
\begin{equation}
R_{\mathrm{epoch}}^{\max}=n(n+f)(r_V+r_P+r_C)+n^2r_B+nr_E.
\label{eq:epoch_reward_budget}
\end{equation}
\Cref{tab:numerical_instantiation} reports this budget and the deposit required per replica. The epoch budget aggregates rewards across both $n$ replicas and $n$ reward-eligible blocks.

\begin{table}[ht]
\centering
\caption{Numerical instantiation of epoch reward budgets and deposits (USD).}
\label{tab:numerical_instantiation}
\renewcommand{\arraystretch}{1.2}
\setlength{\tabcolsep}{10pt}
\begin{tabular}{|c|c|c|}
\hline
Committee size $n$ & Epoch reward budget $R_{\mathrm{epoch}}^{\max}$ & Deposit per replica $d$\\
\hline
30  & $8.01$       & $0.029$ \\
\hline
50  & $32.36$       & $0.072$ \\
\hline
100 & $296.81$      & $0.297$  \\
\hline
150 & $1{,}100.81$ & $0.675$  \\
\hline
200 & $2{,}691.72$ & $1.171$ \\
\hline
\end{tabular}
\end{table}
\section{Conclusion and Future Work}
\label{s:conclusion}

This paper studies incentive issues in PoS-BFT consensus with rational and Byzantine replicas. We formulate protocol execution as an extensive-form Bayesian game, introduce the POC belief to characterize expected utilities, and define four desired incentive properties. We then present IC-BFT, a PoS-BFT protocol with integrated incentive mechanisms. Our analysis shows that, under suitable incentive parameters, IC-BFT satisfies all four incentive properties while preserving safety, liveness, and efficiency.

Our Incentive Compatibility guarantee concerns unilateral deviations and establishes a Bayesian Nash equilibrium under the POC belief. An important direction for future work is to study stronger guarantees against coordinated deviations, such as $(k,t)$-robustness~\cite{abraham2006distributed}. Future work may also investigate incentive guarantees under more general beliefs about Byzantine behavior and network uncertainty, as well as utility models incorporating transaction fees, MEV, and time-dependent valuations. More broadly, we aim to extend the design principles of IC-BFT to other protocol frameworks and to BFT settings with different network assumptions and fault thresholds.

\bibliographystyle{splncs04}
\bibliography{section/ref}

\appendix
\section{Protocol Specification}
\label{app:protocol}

The complete description of IC-BFT is shown in~\Cref{protocol_view,epoch_change,protocol_validity,protocol_reward}

\begin{icprotocol*}{View protocol for replica $i$ in view $v$ of epoch $e$.}[protocol_view]

Let $v$ and $e$ denote the current view number and epoch number, respectively.
Let $L_v$ be the leader of view $v$.
Replica $i$ maintains the most recent $pQC$ and $cQC$, denoted by $pQC^i$ and $cQC^i$, respectively.
Replica $i$ also maintains $sQC^i$ and $eQC^i$, which are used to start and end the current epoch.

\medskip

\begin{icsteps}

\Step{Enter}
\textbf{As a replica.} Upon entering view $v$, start a $12\Delta$-timer for view $v$.
If $cQC^i.view = pQC^i.view$, send $\tuple{\sign{newview_C, e, v}{i}, pQC^i, cQC^i}$ to $L_v$.
Otherwise, send $\tuple{\sign{newview_P, e, v}{i}, pQC^i, \bot}$ to $L_v$.

\Step{Propose}
\textbf{As the leader.} Wait until the timer reaches $4\Delta$.
If at least $2f+1$ valid \textit{newview} messages from distinct replicas have been received
from $\mathcal C_e$, then:
\begin{icitems}
    \item Let $vQC_C$ and $vQC_P$ be the aggregate signatures of $\sign{\mathit{newview}_C, e, v}{*}$ and $\sign{\mathit{newview}_P, e, v}{*}$, respectively.
    
    \item Update $pQC^i$ and $cQC^i$ to the highest corresponding QCs received. Set $pQC=pQC^i$ and select a matching $cQC$ (or $\bot$ if none exists).
    
    \item Let $T$ be a batch of valid transactions, and let $T_f$ be a valid PoF transaction.
    
    \item Broadcast the block $B = \tuple{e, v, pQC, cQC, vQC_C, vQC_P, T, T_f, eQC^i, sQC^i}$
    to $\mathcal{C}_e$.
\end{icitems}

\Step{Prepare}
\begin{icitems}
    \item \textbf{As a replica.}
    If receiving a valid block $B$ from $L_v$ before the timer reaches $8\Delta$, send $\sign{\mathit{vote}_P, B}{i}$ to $L_v$.
    
    \item \textbf{As the leader.}
    Wait until the timer reaches $6\Delta$. If at least $2f+1$ valid $\mathit{vote}_P$ messages have been received from $\mathcal C_e$, update $pQC^i$ to the aggregate signature of $\sign{\mathit{vote}_P, B}{*}$. Broadcast $\tuple{prepare, pQC^i}$ to $\mathcal C_e$.
\end{icitems}

\Step{Commit}
\begin{icitems}
    \item \textbf{As a replica.}
    If receiving a valid $\tuple{\mathit{prepare}, pQC}$ from $L_v$ before the timer reaches $10\Delta$, update $pQC^i$ to $pQC$ and send $\sign{\mathit{vote}_C, pQC}{i}$ to $L_v$.

    \item \textbf{As the leader.}
    Wait until the timer reaches $8\Delta$. If at least $2f+1$ valid $\mathit{vote}_C$ messages have been received from $\mathcal C_e$, update $cQC^i$ to the aggregate signature of $\sign{\mathit{vote}_C, pQC}{*}$. Broadcast $\tuple{\mathit{commit}, cQC^i}$ to $\mathcal C_e$.
\end{icitems}

\Step{End}
\textbf{As a replica.}
If receiving a valid $\tuple{\mathit{commit}, cQC}$ from $L_v$ before the timer reaches $12\Delta$ and $pQC^i.view=cQC.view$, update $cQC^i$ to $cQC$. Wait until the timer reaches $12\Delta$ and enter view $v+1$ unless rule (ii) is triggered.

\RStep{}
If receiving an invalid message from replica $j$, ignore replica $j$ in subsequent executions. If the message contains a valid signature on provably invalid content, record it as a PoF transaction and submit it to $\mathcal C_{e+1}$ during epoch $e+1$.

\RStep{View Synchronization}
If view $v$ fails and $f+1$ views with distinct leaders have failed in the current epoch, set $v\gets v+1$, execute the following steps:

\begin{icitems}
    \item Broadcast $\tuple{\mathit{sync}, e, v}$ to replicas in $\mathcal C_e$, and wait to enter the view.

    \item Upon receiving $f+1$ $\tuple{\mathit{sync}, e, v'}$ messages satisfying $v' \ge v^* \ge v$, if $\tuple{\mathit{sync},e,v^*}$ has not been broadcast by $i$, set $v\gets v^*$ and broadcast $\tuple{\mathit{sync},e,v}$ to $\mathcal C_e$.

    \item Upon receiving $2f+1$ $\tuple{\mathit{sync}, e, v'}$ satisfying $v'\ge v^* \ge v$, enter view $v^*$.
\end{icitems}

\RStep{Epoch-ending Block}
\textbf{As the leader.}
If $v>n$, set $T=T_f=\bot$ in the propose phase.

\end{icsteps}
\end{icprotocol*}
\begin{icprotocol*}{Epoch-change protocol for replica $i$ in epoch $e$.}[epoch_change]


\medskip

\begin{icsteps}



\Step{End Epoch}
\begin{icitems}
    \item Upon receiving a valid $cQC$ of epoch $e$ satisfying $cQC.view \ge n$, update $cQC^i$ and $pQC^i$. Stop executing \Cref{protocol_view}. Let $B^*$ be the first committed block with view number $v\ge n$.  Broadcast $\tuple{\sign{end, e}{i}, pQC^i, cQC^i, B^*}$ to $\mathcal C_e$.

    \item Upon receiving $2f+1$ valid $end$ messages, update $eQC^i$ to the aggregate signature of $\sign{end, e}{*}$. Compute the committee $\mathcal{C}_{e+1}=\mathcal{O}(B^*)$ and send $\tuple{\sign{\mathit{start},e+1,j}{i},eQC^i,pQC^i,cQC^i,B^*}$ to each replica $j\in\mathcal{C}_{e+1}$.
\end{icitems}

\Step{Start Epoch}
\begin{icitems}
    \item Upon receiving $2f+1$ valid $\tuple{\sign{start, e, i}{*}, eQC, pQC, cQC, B^*}$ messages from $\mathcal C_{e-1}$, set $B^*$ as the genesis block of epoch $e$ \footnote{\scriptsize All valid $\mathit{start}$ messages contain the same $B^*$.} and compute the committee $\mathcal C_e=\mathcal O(B^*)$. Set $pQC^i$ and $cQC^i$ to the corresponding certificates carried by any valid $\mathit{start}$ message. Set $eQC^i$ to a valid $eQC$, and set $sQC^i$ to the aggregate signature of $\sign{\mathit{start}, e, i}{*}$. Then enter the first view of epoch $e$.

    \item When acting as the leader and sending a block $B$ to any replica in $\mathcal C_e$, attach $eQC^i$ and $sQC^i$ to the block.
\end{icitems}

\end{icsteps}
\end{icprotocol*}
\begin{icprotocol*}{Validity rules for replica $i$ in view $v$ of epoch $e$.}[protocol_validity]

Replica $i$ validates messages according to the following rules.

\medskip

\begin{icsteps}

\Step{Newview}

\begin{icitems}
    \item For $\tuple{\sign{\mathit{newview}_C, e, v}{*}, pQC, cQC}$, verify $\sign{\mathit{newview}_C, e, v}{*}$. If $cQC.view > cQC^i.view$, verify $cQC$.

    \item For $\tuple{\sign{\mathit{newview}_P, e, v}{*}, pQC, \bot}$, verify $\sign{\mathit{newview}_P, e, v}{*}$. If $pQC.view > pQC^i.view$, verify $pQC$.
\end{icitems}

\Step{Block} For $B=\tuple{e,v,pQC,cQC,vQC_C,vQC_P,T,T_f, eQC, sQC}$, check ($pQC.view\geq pQC^i.view) \land (vQC_C.size+vQC_P.size\geq2f+1) \land (\mathrm{Signer}(vQC_C)\cap\mathrm{Signer}(vQC_P)=\emptyset) \land (cQC.view=pQC.view~\text{if } pQC.view=cQC^i.view)$. Verify $pQC$ (if $cQC=\bot$), $cQC$ (if $cQC\neq\bot$), $vQC_C$, $vQC_P$, $T$, $T_f$, $eQC$ and $sQC$.

\Step{Vote}
Verify the signature and content. The content must be consistent with the message sent by $L_v$.

\Step{Prepare and Commit}
For \tuple{prepare,pQC}, verify $pQC$. For \tuple{commit,cQC}, verify $cQC$.

\Step{Start and End}
\begin{icitems}
    \item For $\tuple{\sign{\mathit{start}, e, i}{*}, eQC, pQC, cQC, B^*}$, check $cQC.view=pQC.view\ge n$, verify $cQC$, $eQC$, and $\sign{\mathit{start}, e, i}{*}$.

    \item For $\tuple{\sign{\mathit{end}, e}{*}, pQC, cQC, B^*}$, check $cQC.view=pQC.view \geq n$, verify $cQC$ and $\sign{\mathit{end}, e}{*}$.
\end{icitems}

\Step{PoF}
Verify the signed content is invalid and undeniable.

\end{icsteps}
\end{icprotocol*}
\begin{icprotocol*}{Incentive settlement protocol for replica $i$ in epoch $e$.}[protocol_reward]

After epoch $e+1$ terminates, rewards and penalties for replicas in $\mathcal C_e$ are settled according to the following rules. Let $\vec{B}=[B_e^1,\ldots,B_e^x,B_{e+1}^1,\ldots,B_{e+1}^y]$ denote the branch from the first committed block of epoch $e$ to the last committed block of epoch $e+1$ whose view number is at most $n$ (the branch is uniquely determined once epoch $e+1$ terminates). Further, let $\vec{B}_e=[B_e^1,\ldots,B_e^x]$ denote the subsequence of blocks in $\vec{B}$ that belong to epoch $e$, and let $\vec{B}_{e+1}=[B_{e+1}^1,\ldots,B_{e+1}^y]$ denote the subsequence of blocks in $\vec{B}$ that belong to epoch $e+1$. Let $\mathcal{L}_e$ denote the set of leaders of blocks in $\vec B_e$ and $\mathcal L_{e+1}$ denote the set of leaders of blocks in $\vec B_{e+1}$.

\medskip

\begin{icsteps}

\Step{Incentives for Newview}
For each block $B\in\vec{B}_e$ with $B.v\le n$, increase the stake of each replica in $B.vQC_P\cup B.vQC_C$ by $r_V$. Increase the stake of $B.v$'s leader by $\beta\bigl(B.vQC_C.size+B.vQC_P.size-2f-1\bigr)r_V$.

\Step{Incentives for Prepare}
For each block $B\in [B_e^2,\ldots,B_e^x,B_{e+1}^1]$ with $B.pQC.view\le n$, increase the stake of each replica in $B.pQC$ by $r_P$. Increase the stake of $B.pQC.view$'s leader by $\beta\bigl(B.pQC.size-2f-1\bigr)r_P$.

\Step{Incentives for Commit}
For each block $B\in [B_e^2,\ldots,B_e^x,B_{e+1}^1]$ with nonempty $B.cQC$ and $B.cQC.view\le n$, increase the stake of each replica in $B.cQC$ by $r_C$. Increase the stake of $B.cQC.view$'s leader by $\beta\bigl(B.cQC.size-2f-1\bigr)r_C$. If $B.vQC_P.size\le f$, increase the stake of each replica in $\mathcal L_e$ by $r_B$.

\Step{Incentives for Ending Epoch}
\begin{icitems} 
\item For each view $v$ such that $n< v<B_{e+1}^1.cQC.view$, decrease the stake of leader $L_v$ by $p_L$. 
\item Increase the stake of each replica in $\mathcal L_e$ by $r_E$. 
\end{icitems}

\Step{Slashing}
For each PoF transaction in $\vec{B}_{e+1}$, decrease the stake of its target (belongs to $\mathcal C_e$) by $d$ and revoke all rewards assigned to it. Distribute the deposit evenly among the unslashed replicas in $\mathcal L_e\cup\mathcal L_{e+1}$ as rewards.

\end{icsteps}
\end{icprotocol*}
\FloatBarrier
\section{Missing Proofs}
\label{app:proofs}

\subsection{Proof of Safety and Liveness under Honest Assumption}
\label{app:consensus-proofs}

\noindent\textbf{Safety.}
For safety, the intra-epoch argument follows the same logic as Hotstuff~\cite{yin2019hotstuff}. The consistency of epoch-change requires an additional argument.

\begin{lemma}
\label{lem:quorum}
For any epoch $e$, if all honest replicas in $\mathcal C_e$ choose the same genesis block $B_e^g$, then no two conflicting blocks can be committed by different honest replicas.
\end{lemma}

\begin{proof}
Suppose, for contradiction, that the statement does not hold. Consider two conflicting blocks $B_1$ and $B_2$ that are directly committed by different honest replicas in epoch $e$ (such blocks must exist by assumption). Let their corresponding $pQC$s be $pQC_1$ and $pQC_2$, respectively. Without loss of generality, assume that $B_1.view=v_1$, $B_2.view=v_2$, and $v_1\le v_2$. If $v_1=v_2$, then by the pigeonhole principle, $pQC_1$ and $pQC_2$ must contain at least $2\cdot(2f+1)-n=f+1$ signatures from the same replicas, among which at least one is from an honest replica. According to the protocol, an honest replica sends at most one $vote_P$ for one block in the same view, which leads to a contradiction. If $v_1<v_2$, then in view $v_1$, at least $f+1$ honest replicas update their local $pQC$ to $pQC_1$ before sending $vote_C$. Let $\mathcal H$ denote the set of these replicas. Since $B_2$ conflicts with $B_1$, there must exist a block $B'$ on the branch of $B_2$ such that $B'.view>v_1$ and $B'.pQC.view<v_1$. According to the protocol, replicas in $\mathcal H$ will not send $vote_P$ for $B'$. Therefore, $B'$ cannot obtain a $pQC$, which leads to a contradiction (since $B'$ cannot appear on the branch of $B_2$).
\end{proof}

\begin{lemma}
\label{lem:genesis}
For any epoch $e$, if all honest replicas in $\mathcal C_e$ start from the same genesis block $B_e^g$, then all honest replicas in $\mathcal C_{e+1}$ start epoch $e+1$ from the same genesis block $B_{e+1}^g$.
\end{lemma}

\begin{proof}
We call the first committed block in epoch $e$ with $view\ge n$ the \textit{boundary block} of epoch $e$. According to the protocol, the genesis block of epoch $e+1$ is exactly the boundary block of epoch $e$. By \Cref{lem:quorum}, all honest replicas in $\mathcal C_e$ must commit the same boundary block. Therefore, they include the same block $B^*$ in their $start$ messages. Hence, after receiving $2f+1$ valid $start$ messages, all honest replicas in $\mathcal C_{e+1}$ start epoch $e+1$ from the same genesis block $B_{e+1}^g=B^*$.
\end{proof}

\begin{theorem}
\label{thm:safety}
If all non-Byzantine replicas follow the protocol, then IC-BFT satisfies safety.
\end{theorem}

\begin{proof}
We prove the theorem by induction on the epoch number. For the initial epoch $0$, all honest replicas start executing the protocol from the hard-coded genesis block $B_0^g$. By \Cref{lem:quorum}, the blocks committed by all honest replicas at the same height in epoch $0$ must be identical. Now assume that all honest replicas in $\mathcal C_e$ start epoch $e$ from the same genesis block $B_e^g$. By \Cref{lem:quorum}, the blocks committed by these replicas at the same height in epoch $e$ must be identical. Furthermore, by \Cref{lem:genesis}, all honest replicas in $\mathcal C_{e+1}$ will start epoch $e+1$ from the same genesis block $B_{e+1}^g$. Since blocks following the boundary block within each epoch contain no transactions, the committed transaction sequences of honest replicas are consistent.
\end{proof}

\noindent\textbf{Liveness.}
We next prove liveness. We first consider the commit progress of epochs started after GST, and then show that epochs started before GST can eventually recover progress, which completes the proof. For clarity, we say that an epoch $e$ is \textit{after GST} if the first honest replica in $\mathcal C_e$ starts epoch $e$ after GST. We first give an upper bound on the time skew with which replicas enter the same epoch after GST.

\begin{lemma}
\label{lem:epoch_sync}
For any epoch $e$ after GST, all honest replicas in $\mathcal C_e$ enter epoch $e$ within $3\Delta$.
\end{lemma}

\begin{proof}
Let $t$ denote the time at which the first honest replica in $\mathcal C_e$ starts epoch $e$. According to the protocol, this replica must have received at least $2f+1$ valid $start$ messages, among which at least $f+1$ are from honest replicas in $\mathcal C_{e-1}$. These replicas must have broadcast $end$ messages to $\mathcal C_{e-1}$, which contain a valid $cQC$ with $cQC.view\ge n$. Since $t\ge GST$, all honest replicas in $\mathcal C_{e-1}$ will receive a valid end message carrying this $cQC$ before $t+\Delta$, and then broadcast their own end messages. Therefore, all honest replicas in $\mathcal C_{e-1}$ will obtain a valid $eQC$ and broadcast it to $\mathcal C_e$ before $t+2\Delta$. Finally, before $t+3\Delta$, all honest replicas in $\mathcal C_e$ will receive $2f+1$ valid $start$ messages and start epoch $e$.
\end{proof}

Next, we prove the key liveness lemma for epochs after GST. The following lemma shows that a view with honest leader either commits a new block or leads honest replicas to end the epoch.

\begin{lemma}
\label{lem:sync_commit}
For any epoch $e$ after GST and any view $v$ with an honest leader, every honest replica in $\mathcal C_e$ either commits a new block in view $v$ or receives a valid $end$ message before leaving the view.
\end{lemma}

\begin{proof}
Let $\mathcal H$ denote the set of all honest replicas in $\mathcal C_e$, where $|\mathcal H|\ge 2f+1$. Let $t$ denote the time at which the first replica in $\mathcal H$ enters view $v$. By \Cref{lem:epoch_sync} and the fact that each view has a fixed length of $12\Delta$, all replicas in $\mathcal H$ enter view $v$ and send either a $newview_C$ or $newview_P$ message to the leader before time $t+3\Delta$. The leader of view $v$ receives these $newview$ messages before its timer reaches $3\Delta+\Delta=4\Delta$. Since the leader of view $v$ is honest, it includes valid transactions, $vQC_C$, and $vQC_P$ in the block, where $vQC_C.size+vQC_P.size\ge|\mathcal H|\ge2f+1$. Moreover, the $pQC$ selected by the leader is no lower than any $pQC$
held by replicas in $\mathcal H$, and the leader includes a matching
$cQC$ whenever one is available. Therefore, the block created by the leader is considered valid by all replicas in $\mathcal H$.

The leader broadcasts the block when its timer reaches $4\Delta$. Hence, all replicas in $\mathcal H$ receive the block before their timers reach $4\Delta+\Delta+3\Delta=8\Delta$\footnote{Here we need to consider the case where the leader may enter view $v$ up to $3\Delta$ later than the first replica entering view $v$.}. Since the block is valid, all replicas in $\mathcal H$ send $vote_P$. Therefore, the leader forms a $pQC$ and broadcasts a $prepare$ message before its timer reaches $4\Delta+\Delta+\Delta=6\Delta$. Similarly, replicas in $\mathcal H$ receive the $prepare$ message and send $vote_C$ before their timers reach $6\Delta+\Delta+3\Delta=10\Delta$. The leader forms a $cQC$ and broadcasts a $commit$ message before its timer reaches $6\Delta+\Delta+\Delta=8\Delta$. All replicas in $\mathcal H$ receive the commit message before their timers reach $10\Delta+\Delta+\Delta=12\Delta$, and therefore commit the block in this view.

It remains to consider the case where some replica in $\mathcal H$ receives a valid $end$ message before its timer reaches $12\Delta$. This may be sent by the leader itself if its $cQC$ satisfies $cQC.view\ge n$. If the $end$ message is sent by another replica, then that replica only needs to enter the epoch-ending phase and broadcast the $end$ message. The requirement of the lemma is satisfied in both cases.
\end{proof}

\begin{corollary}
\label{cor:no_view_sync}
For any epoch $e$ after GST, no honest replica in $\mathcal C_e$ triggers view synchronization.
\end{corollary}

\begin{proof}
Since at most $f$ different leaders in the committee are Byzantine, $f+1$ failed views with distinct leaders would include at least one honest leader view. By \Cref{lem:sync_commit}, before the epoch ends, all honest replicas in $\mathcal C_e$ must commit a block in any view of an honest leader. Therefore, it is impossible that $f+1$ views with distinct leaders fail to commit a block, and the condition for view synchronization in \Cref{protocol_view} is never triggered.
\end{proof}

We now discuss epochs that are not after GST. Specifically, the following lemma ensures that replicas eventually enter the same view after GST and continue committing new blocks.

\begin{lemma}
\label{lem:async_commit} 
For any epoch $e$ that is not after GST, all honest replicas in $\mathcal C_e$ eventually receive a valid end message.
\end{lemma}

\begin{proof}
We only need to consider the nontrivial case where all honest replicas trigger view synchronization because they are unable to commit a block. Otherwise, honest replicas will continue to commit new blocks within finite time. Once an honest replica commits a block whose view number is at least $n$, it broadcasts an $end$ message. After GST, all honest replicas will receive this $end$ message within $\Delta$ and consequently terminate epoch $e$.

Consider a time $t$ after GST at which all honest replicas trigger view synchronization. Let the view numbers carried by their $[sync,e,v]$ messages be ordered as $v_1\ge v_2\ge\cdots\ge v_m$, where $m\ge 2f+1$. All honest replicas receive these $sync$ messages within $\Delta$. According to the view-synchronization rules in \Cref{protocol_view}, every honest replica in a view lower than $v_{f+1}$ broadcasts $[sync,e,v_{f+1}]$ before $t+\Delta$. Therefore, before $t+2\Delta$, every honest replica has either entered view $v_{f+1}$ or entered or requested a higher view. If no new block is committed during the subsequent $12\Delta$, all honest replicas broadcast $sync$ messages with view numbers at least $v_{f+1}+1$. Repeating this process, honest replicas eventually reach view $v_1+1$ unless a new block is committed in the meantime.

Let $t'$ be the time at which the first honest replica enters view $v_1+1$. Since no honest replica can request a higher view before some honest replica completes view $v_1+1$, among the $2f+1$ $sync$ messages received by this replica, at least $f+1$ are $\tuple{sync,e,v_1+1}$ messages from honest replicas. All honest replicas receive these $sync$ messages within $\Delta$ and broadcast $\tuple{sync,e,v_1+1}$ if they have not already done so. Therefore, before $t'+2\Delta$, every honest replica receives at least $2f+1$ $\tuple{sync,e,v_1+1}$ messages and enters view $v_1+1$.

If the leader of view $v_1+1$ is honest, since honest replicas enter this view within a time skew of at most $2\Delta<3\Delta$, the argument in \Cref{lem:sync_commit} guarantees that all honest replicas commit a new block. If the leader of view $v_1+1$ is Byzantine and no honest replica commits a new block in this view, view synchronization is triggered again. By the above argument and the round-robin leader rotation, honest replicas will eventually enter a view led by an honest leader and commit a new block or receive a valid $end$ message.

By repeatedly applying the above argument, honest replicas continue to commit new blocks until a block with view number at least $n$ is committed. Since an honest replica then broadcasts an $end$ message, all honest replicas eventually receive a valid $end$ message.
\end{proof}

\begin{theorem}
\label{thm:liveness}
If all non-Byzantine replicas follow the protocol, then IC-BFT satisfies liveness.
\end{theorem}

\begin{proof}
We prove the theorem by induction on the epoch number. For the base case of the initial epoch $0$, all honest replicas in $\mathcal C_0$ start executing the protocol within finite time. By \Cref{lem:async_commit}, all honest replicas in $\mathcal C_0$ eventually receive at least $2f+1$ valid $end$ messages and broadcast $start$ messages to $\mathcal C_1$, which is well-defined once epoch $0$ ends. Therefore, all honest replicas in $\mathcal C_1$ eventually start epoch $1$. Now suppose that all honest replicas in $\mathcal C_e$ have started epoch $e$. If epoch $e$ is not after GST, then by \Cref{lem:async_commit}, all honest replicas eventually receive a valid $end$ message. If epoch $e$ is after GST, then by repeatedly applying \Cref{lem:sync_commit}, all honest replicas eventually receive a valid $end$ message. In either case, all honest replicas eventually broadcast $end$ messages and, after receiving sufficiently many valid $end$ messages, broadcast $start$ messages to $\mathcal C_{e+1}$. Therefore, all honest replicas in $\mathcal C_{e+1}$ eventually start epoch $e+1$. Consequently, the protocol continues executing across epochs and continuously commits new blocks. In particular, in every epoch that starts after GST, an honest leader eventually includes valid transactions in a block and commits them.
\end{proof}

We finally present a useful lemma showing that, in any epoch after GST, an honest leader is guaranteed to complete the reward settlement for its block. This lemma will be used in the analysis of the incentive properties.

\begin{lemma}
\label{lem:honest_reward}
For any epoch $e$ after GST and any view $v\le n$ led by an honest leader $L_v$, the rewards generated by the block of view $v$ are eventually settled.
\end{lemma}

\begin{proof}
Consider any view $v\le n$ led by an honest leader $L_v$, and let $B^*$ denote the block generated in this view. Let the $pQC$ and $cQC$ of $B^*$ be denoted by $pQC^*$ and $cQC^*$, respectively. By \Cref{lem:sync_commit}, all honest replicas commit $B^*$ before the end of the view and update their local $pQC$ and $cQC$ to $pQC^*$ and $cQC^*$. 

If $v<n$, before the honest replicas update their $pQC$, any block proposed in a subsequent view must carry $pQC^*$ to be considered valid. Moreover, since honest replicas send only $newview_C$ messages to the leaders of subsequent views, no valid block can satisfy $vQC_P.size> f$ (there are at most $f$ Byzantine replicas in $\mathcal C_e$). Therefore, the first new block prepared in a subsequent view must carry $pQC^*$ and $cQC^*$, with the corresponding $vQC_P.size\le f$. By \Cref{thm:liveness}, the rewards generated by $B^*$ (including $r_V$, $r_P$, $r_C$, and $r_B$) are eventually settled. 

If $v=n$, since the honest leader directly sends all honest replicas an $end$ message carrying $pQC^*$ and $cQC^*$, all honest replicas subsequently broadcast $start$ messages carrying $pQC^*$ and $cQC^*$ to $\mathcal C_{e+1}$. After epoch $e+1$ starts and before any honest replica in $\mathcal C_{e+1}$ updates its local $pQC$, every honest replica sends the leader a $newview_C$ message carrying $pQC^*$ and $cQC^*$. This ensures that any valid block must carry $pQC^*$ and $cQC^*$ and that its corresponding $vQC_P.size\le f$. Again, by \Cref{thm:liveness}, the rewards generated by $B^*$ are eventually settled after epoch $e+1$ ends.
\end{proof}

\subsection{Proof of Individual Rationality}
\label{app:ir-proofs}

\begin{lemma}
\label{lem:reward_lb}
If rational replica $i$ joins $\mathcal{C}_e$ and all rational replicas follow the
honest strategy, then its expected reward for epoch $e$ satisfies $\bar{r}_i((\sigma_i^{H},\vs{-i}^{H})\mid I_e^0)\ge(2f+1)(r_V+r_P+r_C+r_B)+r_E.$
\end{lemma}

\begin{proof}
Since leaders in epoch $e$ are selected in a round-robin order and $|\mathcal B_e|\le f$, among the first $n=3f+1$ views there are at least $2f+1$ rational-leader views. For each such view, by \Cref{lem:honest_reward}, the block directly committed in this view eventually has its reward settled, and replica $i$ receives at least $r_V+r_P+r_C+r_B$. After epoch $e$ is completed, replica $i$ also receives the epoch-ending reward $r_E$. Therefore, the expected reward of replica $i$ satisfies $\bar{r}_i((\sigma_i^{H},\vs{-i}^{H})\mid I_e^0)\ge(2f+1)(r_V+r_P+r_C+r_B)+r_E.$
\end{proof}

\begin{lemma}
\label{lem:cost_ub}
If rational replica $i$ joins $\mathcal{C}_e$ and all rational replicas follow the honest strategy, then its expected cost during epoch $e$ satisfies $\bar{c}_i((\sigma_i^{H},\vs{-i}^{H})\mid I_e^0)\le(36f+1)c_S+(70f+3)c_V+(3f+1)c_T$.
\end{lemma}

\begin{proof}
We first consider the cost for replica $i$ to start epoch $e$. In the start phase, replica $i$ needs to verify at most $3f+1$ $start$ messages from $\mathcal{C}_{e-1}$. Each $start$ message requires at most three signature verifications. During epoch $e$, replica $i$ needs to verify the $sQC$ and $eQC$ carried by at most $3f$ other replicas. Therefore, the cost related to starting epoch $e$ is at most $(15f+3)c_V$.

Next, we consider the cost for replica $i$ to participate in the view protocol as a non-leader. Since leaders are selected in a round-robin order, replica $i$ participates in at most $4f$ views as a non-leader replica. In each such view, the sending cost of replica $i$ is at most $3c_S$. Verifying a block costs at most $4c_V+c_T$ (without counting for $sQC$ and $eQC$). Verifying the $prepare$ and $commit$ messages costs at most $2c_V$. Therefore, the total cost of replica $i$ as a non-leader is at most $12fc_S+24fc_V+3fc_T$.

We then consider the cost for replica $i$ as a leader. Since leaders are selected in a round-robin order, replica $i$ acts as the leader at most twice in epoch $e$. In each leader view, replica $i$ needs to broadcast the block, the $prepare$ message, and the $commit$ message, so the sending cost is at most $9fc_S$. When constructing the block, verifying transactions and PoF transactions costs at most $c_T+fc_V$. In addition, verifying $newview$ messages and vote messages costs at most $12fc_V$. Therefore, the total cost of replica $i$ as a leader is at most $18fc_S+25fc_V+c_T$.

Finally, we consider the end phase. Replica $i$ needs to broadcast an $end$ message to $\mathcal{C}_e$ and send $start$ messages to the replicas in $\mathcal{C}_{e+1}$. Meanwhile, replica $i$ needs to verify at most $3f$ $end$ messages from other replicas, and each $end$ message requires at most two signature verifications. Therefore, the cost related to ending epoch $e$ is at most $(6f+1)c_S+6fc_V$.

Since view synchronization is not triggered under the POC belief, it does not incur any additional expected cost. Summing up the above parts, the expected cost of replica $i$ in epoch $e$ satisfies $\bar{c}_i((\sigma_i^{H},\vs{-i}^{H})\mid I_e^0)\le(36f+1)c_S+(70f+3)c_V+(3f+1)c_T$.
\end{proof}

\IR*

\begin{proof}
Consider any rational replica $i$ that joins committee $\mathcal{C}_e$ and follows the honest strategy throughout epoch $e$. Lemmas~\ref{lem:reward_lb} and~\ref{lem:cost_ub} give the lower bound on the expected reward and the upper bound on the expected cost, denoted by $R_e^{\min}$ and $C_e^{\max}$, respectively. Since replica $i$ follows the honest strategy, $\bar{p}_i(\sigma_i^H,\vs{-i}^H\mid I_e^0)=0$. Therefore,
\begin{equation*}
\begin{aligned}
\bar{u}_i((\sigma_i^H,\vs{-i}^H)\mid I_e^0)
&= \bar{r}_i((\sigma_i^H,\vs{-i}^H)\mid I_e^0)
 - \bar{c}_i((\sigma_i^H,\vs{-i}^H)\mid I_e^0)
 - \bar{p}_i((\sigma_i^H,\vs{-i}^H)\mid I_e^0)\\
&\geq R_e^{\min}-C_e^{\max}>0 .
\end{aligned}
\end{equation*}
Thus, replica $i$ obtains a strictly positive expected utility by joining committee $\mathcal{C}_e$ and following the honest strategy, which proves individual rationality.
\end{proof}

\subsection{Proof of Incentive Compatibility}
\label{app:ic-proofs}

In the following proofs, utilities are evaluated under the POC belief. Specifically, for a rational replica $i\in\mathcal R_e$, at the initial information set $I_e^0$, the prior probability that any other replica $j\in\mathcal C_e$ is Byzantine is $\frac{f}{3f}=\frac13$. This belief is updated only after observing deviation evidence. In the following lemmas, we first focus on the nontrivial case where every unidentified replica in $\mathcal C_e$ has posterior Byzantine probability $\gamma\in[\frac{1}{2f+1},\frac13]$. The trivial case $\gamma=0$ will be discussed at the end.

We call a strategy \textit{equivalent honest} if, at every information set, it produces the same protocol outcome as the honest strategy. For example, when a leader verifies the $pQC$s or $cQC$s carried in $newview$ messages, it may skip verifying a lower-view QC once a higher-view valid QC has already been verified. This produces the same protocol outcomes as verifying every QC, while saving cost. We do not regard such equivalent honest behaviors as deviation\footnote{We can modify the protocol code to turn these equivalent honest strategies into strictly honest strategies, but doing so would make the protocol description less clear.}. Therefore, in the following proofs, we no longer distinguish between honest strategies and equivalent honest strategies.

We organize the following deviation analysis by classes of information sets arising throughout protocol execution, according to the replica's role, the protocol phase, and the information available to it.

\begin{lemma}
\label{lem:epoch-end}
A rational replica has no incentive to deviate from the protocol-specified behavior for ending an epoch if $r_E>(2f+1)[9c_S+(n+15)c_V]$.
\end{lemma}

\begin{proof}
Consider a rational replica $i\in\mathcal{R}_e$. We first analyze an information set $I_1$ where $i$ has received at least $2f+1$ $end$ messages and a valid $cQC$ satisfying $cQC.view\geq n$. The honest behavior is to verify enough $\sign{end,e}{*}$ signatures to form an $eQC$ and send $start$ messages to $\mathcal{C}_{e+1}$. 

We first consider the deviation of incomplete verification. Suppose $i$ has identified $m<f$ Byzantine replicas and includes $k\geq1$ unchecked signatures from unidentified replicas in the $eQC$. Under the POC belief, among the remaining $3f-m$ unidentified replicas, $2f$ are rational and $f-m$ are Byzantine. Hence, the probability that at least one unchecked signature is invalid is $p_k=1-\binom{2f}{k}/\binom{3f-m}{k}\geq1-\binom{2f}{k}/\binom{2f+1}{k}=\frac{k}{2f+1}.$ The resulting invalid $eQC$ prevents the required $sQC$ from being formed with probability at least $1/n$.\footnote{Here we assume that replicas in $\mathcal C_{e+1}$ verify $start$ messages in a random order, which minimizes the probability that the invalid $eQC$ is checked.} Therefore, the expected utility gain from skipping these verifications is at most $kc_V-\frac{p_k}{n}r_E\leq k\left(c_V-\frac{r_E}{n(2f+1)}\right).$ Thus, no such deviation is profitable if $r_E>n(2f+1)c_V$. Next, consider the deviation of incomplete dissemination. An omitted recipient is rational with probability at least $(2f+1)/n$, in which case Byzantine replicas can withhold their $start$ messages and prevent the recipient from forming an $sQC$. Even allowing the deviation to save all costs, at most $3fc_V+nc_S$, any deviation involving incomplete dissemination is unprofitable if $r_E>\frac{n}{2f+1}(3fc_V+nc_S).$

We next consider an information set $I_2$ where $i$ has received an $end$ message but has not yet confirmed a valid $cQC$ satisfying $cQC.view\geq n$. Let $c_1\leq 3fc_V+nc_S$ denote the expected cost of honestly completing the epoch change after reaching $I_1$. If the carried $cQC$ is valid, which occurs with probability $1-\gamma$, verifying and disseminating the $end$ message incurs at most $3fc_S+c_V$ before reaching $I_1$. Otherwise, at most $f$ additional complete views are needed before $i$ receives a valid $end$ message, incurring at most $15fc_S+22fc_V$. Hence, the expected utility gain from the honest continuation is at least $r_E-c_1-(3fc_S+c_V)-\gamma(15fc_S+22fc_V).$
If $i$ broadcasts the $end$ message without verification, then with probability at most $1-\gamma$ the message is valid and the execution reaches $I_1$. Its expected utility gain is therefore at most $(1-\gamma)(r_E-c_1)-2fc_S.$ Accounting for the common broadcast cost in comparing the two strategies, this deviation is unprofitable if $r_E>(15f+n)c_S+9nc_V$.
If $i$ omits broadcasting to at least one required recipient, the epoch change succeeds with probability at most $\gamma$ under the POC belief. Even ignoring all costs incurred by such a deviation, its expected utility gain is at most $\gamma(r_E-c_1)$, which yields a weaker condition. If $i$ neither verifies nor broadcasts the message, epoch $e$ cannot terminate and it cannot obtain reward $r_E$, which is weaker as well. Combining these conditions proves the lemma.
\end{proof}

Next, we consider information sets where replicas need to continue processing blocks in the view greater than $n$. Even in an epoch after GST (consistent with the POC belief), such information sets may arise due to Byzantine leaders. Therefore, we need to ensure that a rational replica has incentive to complete the epoch, even if it cannot obtain rewards from committing such blocks.

\begin{lemma}
\label{lem:leader-end}
A rational replica has no incentive to deviate from the protocol-specified behavior when leading a view $v>n$ if $p_L>(2f+1)(6fc_S+12fc_V)$.
\end{lemma}

\begin{proof}
Consider a rational replica $i\in\mathcal{R}_e$ acting as the leader of a view $v>n$. By \Cref{lem:epoch-end}, once the protocol reaches the epoch-ending phase, a rational replica has no incentive to deviate. Therefore, we only compare the incremental utility induced by the leader's actions in the current view. We first consider an information set $I_1$ where $i$ has received at least $2f+1$ $vote_C$ messages. Honestly verifying the required votes and broadcasting the resulting $cQC$ incurs a cost of at most $3fc_V$ and avoids the penalty $p_L$. If $i$ neither verifies nor broadcasts, it saves at most this cost but incurs $p_L$. Partial verification and partial broadcast are handled analogously to \Cref{lem:epoch-end}. Hence,
$p_L>3fc_V$ suffices to rule out deviations at $I_1$.

Next, consider an information set $I_2$ where $i$ has received at least $2f+1$ $vote_P$ messages. Completing the remaining protocol steps costs at most $3fc_S+6fc_V$ and avoids $p_L$. If $i$ neither verifies nor broadcasts, it instead incurs $p_L$. Partial verification incurs the penalty with probability at least $\gamma$, while partial broadcast incurs it with probability at least $1-\gamma$. Thus, since $\gamma\geq1/(2f+1)$, all such deviations are unprofitable if
$p_L>(2f+1)(3fc_S+6fc_V).$

Finally, consider an information set $I_3$ where $i$ has received at least $2f+1$ $newview$ messages. Honestly completing the view incurs a remaining cost of at most $6fc_S+12fc_V$
and avoids $p_L$. The same argument as for $I_2$ shows that neither abandoning the view nor partially verifying or broadcasting is profitable if $p_L>(2f+1)(6fc_S+12fc_V).$ Combining these conditions proves the lemma.
\end{proof}

\begin{lemma}
\label{lem:replica-end}
A rational replica has no incentive to deviate from the protocol-specified behavior when participating as a non-leader in a view $v>n$ if $d>18fc_S+30fc_V$.
\end{lemma}

\begin{proof}
Consider a rational replica $i\in\mathcal R_e$. We first consider deviations that omit a required $newview$ or vote. Under the POC belief, if $i$ omits any such message, Byzantine replicas can prevent the current block from being committed. We compare the expected cost before reaching information set $I_2$ in \Cref{lem:epoch-end}. Let $c_R$ denote the cost of honestly participating in a view as replica and $c_L$ the cost as a leader. From the protocol, $c_R\leq 3c_S+6c_V$ and $c_L\geq 4fc_S+6fc_V.$

Suppose there are $k\geq1$ leaders not yet identified as Byzantine before $i$ next acts as a leader. Let $q_j$ denote the probability that any given $j$ such leaders are Byzantine, with $q_0=1$. Since Byzantine identities are sampled without replacement,
$q_j=\binom{2f\gamma/(1-\gamma)}{j}\Big/\binom{2f/(1-\gamma)}{j}$. The expected cost from honestly participating is $C_k=c_R\sum_{j=0}^{k-1}q_j+q_kc_L$. If $i$ omits the required message in the current view, that view can be forced to fail, leaving the continuation with cost $C_{k-1}$. Since $C_k-C_{k-1}=q_{k-1}c_R+(q_k-q_{k-1})c_L\leq q_{k-1}[c_R-(1-\gamma)c_L]\leq0,$ omitting any required message cannot reduce the expected cost.

It remains to consider sending a message without verification. Starting from the beginning of a non-leader view, honest participation costs at most $3c_S+6c_V$. If the current leader is Byzantine, in the worst case, $i$ then executes at most $f$ additional views before reaching the epoch-ending phase: the first $f-1$ are led by Byzantine replicas and fail, while $i$ acts as the leader of the last view and completes the commit. The total additional cost is at most $(12f-3)c_S+(18f-6)c_V$. Hence, the expected cost of honest participation is at most $3c_S+6c_V+\gamma[(12f-3)c_S+(18f-6)c_V]$. Sending a vote without verification can save no more than this amount, while it incurs the slashing penalty $d$ with probability at least $\gamma$. Therefore, such a deviation is unprofitable if $d>18fc_S+30fc_V$.
\end{proof}

Next, we consider information sets in normal views with view numbers at most $n$, where committed blocks can generate QC-based rewards. Since these views have the same structure, it suffices to analyze a generic view.

\begin{lemma}
\label{lem:leader-normal}
A rational replica has no incentive to deviate from the protocol-specified behavior when leading a view $v\le n$ if $r_C>(2f+1)(3c_S+nc_V)$, $r_P>(2f+1)(3c_S+4nc_V+c_T)$, $r_B>\frac{9}{2}f(c_S+c_V)$, $r_V>3c_V+r_B$, and $d>2nc_V$.
\end{lemma}

\begin{proof}
Consider a rational replica $i\in\mathcal R_e$ acting as the leader of view $v\le n$. 
We first analyze its behavior at an information set $I_1$ where it has received at least $2f+1$ $vote_C$ messages. The cost of honestly verifying all $vote_C$ messages and broadcasting the resulting $cQC$ is at most $3fc_S+3fc_V$. This ensures that a valid $cQC$ is received by all rational replicas. These replicas will then send $newview_C$ messages carrying this $cQC$ in subsequent views, which guarantees that the size of the corresponding $vQC_P$ is at most $f$. By rule (2) in \Cref{protocol_validity}, any block in a subsequent view cannot obtain a $pQC$ without containing this $cQC$. Therefore, the reward for the $cQC$ must be settled according to rule (3) in \Cref{protocol_reward}. The expected utility gain from the honest behavior is at least $r_C+r_B-3fc_S-3fc_V$. If the leader broadcasts before verifying $2f$ valid votes (besides its own vote), then with probability at least $\gamma$, the resulting $cQC$ is invalid. Relative to the honest strategy, the expected utility loss is at least $\gamma(r_C+r_B)-3fc_V$. If the leader stops verification after obtaining $2f$ valid votes, then it loses the expected linear reward from additional valid votes, the utility loss is at least $(1-\gamma)\beta r_C-c_V$\footnote{We assume $\beta\geq1$, which is consistent with the sufficient condition for Incentive Security in \Cref{thm:IS}.}. If the leader only partially broadcasts, its expected utility loss relative to the honest strategy is at least $(1-\gamma)r_B-3fc_S-3fc_V$, because Byzantine replicas may cause the formation of a $vQC_P$ whose size is greater than $f$, thereby preventing the additional reward $r_B$ from being settled. If the leader neither verifies nor broadcasts, then the expected utility gain is $0$. Therefore, as long as $r_C>n(2f+1)c_V$ and $r_B>\frac{9}{2}f(c_S+c_V)$, a rational replica has no incentive to deviate at $I_1$.

Next, consider the information set $I_2$ where the leader has received at least $2f+1$ $vote_P$ messages. Analogous to the argument above, if the leader broadcasts before completing the verification of $2f$ valid votes, then the expected utility loss relative to the honest strategy is at least $\gamma r_P-3fc_V$. If the leader stops verification after completing the verification of $2f$ valid votes, then the expected utility loss relative to the honest strategy is at least $(1-\gamma) r_P-c_V$. If the leader only partially broadcasts, then the expected utility loss relative to the honest strategy is at least $(1-\gamma) r_C-3fc_S-3fc_V$. If the leader neither verifies nor broadcasts, then the expected utility gain is $0$. Therefore, as long as $r_P>n(2f+1)c_V$ and $r_C>\frac{9}{2}f(c_S+c_V)$, a rational replica has no incentive to deviate at $I_2$.

Finally, consider the information set $I_3$ where the leader has received at least $2f+1$ $newview$ messages. The leader has no incentive to choose a lower-view $pQC$ or $cQC$, since the block cannot be committed under the POC belief. When more than $f$ $newview_P$ messages are valid and the highest $cQC$ and $pQC$ satisfy $cQC.view=pQC.view$, including these $newview_P$ messages in $vQC_P$ brings additional newview reward but may forfeit $r_B$. Thus, the marginal gain is at least $r_V-r_B$, since $r_B$ cannot be obtained according to rule (3) in \Cref{protocol_reward}. The cost of honestly verifying and broadcasting is at most $3fc_S+7fc_V+c_T$, taking into account possible PoF transactions received by the leader and the necessary transaction verification. If the leader does not complete the verification of $2f$ valid $newview$ signatures or the verification of the highest $pQC$ and $cQC$, then its expected utility loss relative to honest strategy is at least $\gamma (r_V+r_P)-7fc_V-c_T$. If the leader stops after verifying only $2f$ valid $newview$ signatures or refuses to include more than $f$ $newview_P$ messages, then the expected utility loss relative to the honest strategy is at least $(1-\gamma)(r_V-r_B)-c_V$. For a received PoF transaction, omitting it without verification incurs an expected utility loss of at least $\frac{d}{2n}-c_V$. Including it without verification makes the block invalid with probability at least $\gamma'\ge\frac{1}{2f+1}$. If the leader only partially broadcasts, then its expected utility loss relative to the honest strategy is at least $(1-\gamma) (r_V+r_P)-3fc_S-7fc_V-c_T$. If the leader neither verifies nor broadcasts, then its expected utility gain is $0$. Therefore, as long as $r_V>\frac{3}{2}c_V+r_B$, $r_P>(2f+1)(3c_S+7fc_V+c_T)$ and $d>2nc_V$, a rational replica has no incentive to deviate at $I_3$. 

Combining the above conditions proves the lemma.
\end{proof}

\begin{lemma}
\label{lem:replica-normal}
A rational replica has no incentive to deviate from the protocol-specified behavior when participating as a non-leader in a view $v\le n$ if $r_B>\frac{3}{2}c_V$, $r_C>\frac{3}{2}c_S+3c_V$, $r_P>\frac{3}{2}(c_S+6c_V+c_T)$, $r_V>\frac{3}{2}c_S+(2f+1)c_V$, and $d>(2f+1)(c_S+6c_V+c_T)$.
\end{lemma}

\begin{proof}
Consider a rational replica $i\in\mathcal R_e$ and a view $v\le n$. 
We first analyze its behavior at an information set $I_1$ where it receives a commit message. Since the epoch-ending case $v=n$ is covered by \Cref{lem:epoch-end}, we only consider $commit$ messages in views $v<n$. If the $commit$ message is valid, which occurs with probability at least $1-\gamma$, and replica $i$ has sent $vote_C$, then verifying the $cQC$ and sending $newview_C$ with this $cQC$ in subsequent views yields an expected utility gain of at least $(1-\gamma)r_B-c_V$ compared with not verifying it and sending $newview_P$. If replica $i$ sends $newview_C$ with a lower $cQC$, then it incurs an expected utility loss of at least $\gamma r_V-c_V>0$, because it will be ignored by the next leader\footnote{This occurs when the current leader creates a $cQC$ containing $i$'s $vote_C$, since other replicas can then determine that $i$ did not follow the protocol.}. Therefore, as long as $r_B>\frac{3}{2}c_V$ and $r_V>(2f+1)c_V$, a rational replica has no incentive to deviate at $I_1$.

Next, consider the information set $I_2$ where the replica receives a $prepare$ message. The expected utility gain from honestly verifying and sending $vote_C$ is at least $(1-\gamma)r_C-c_S-c_V$. If replica $i$ sends $vote_C$ without verification, then it is slashed with probability $\gamma$, and its expected utility gain is at most $(1-\gamma)r_C-\gamma d$. If it neither verifies nor sends $vote_C$, then the expected utility gain is $0$. Therefore, as long as $r_C>\frac{3}{2}c_S+3c_V$ and $d>(2f+1)(c_S+2c_V)$, a rational replica has no incentive to deviate at $I_2$.

Next, consider the information set $I_3$ where the replica receives a block. By an argument analogous to the one above, the expected utility gain from honestly verifying and sending $vote_P$ is at least $(1-\gamma)r_P-c_S-6c_V-c_T$, including the verification of possible PoF transactions, $sQC$, and $eQC$. If replica $i$ sends $vote_P$ without verification, then its expected utility gain is at most $(1-\gamma)r_P-\gamma d$. If it neither verifies nor sends $vote_P$, then the expected utility gain is $0$. If the block format does not satisfy the requirements in \Cref{protocol_validity}, the replica has no incentive to verify or vote for it, since under the POC belief such a block cannot obtain enough votes. Therefore, as long as $r_P>\frac{3}{2}(c_S+6c_V+c_T)$ and $d>(2f+1)(c_S+6c_V+c_T)$, a rational replica has no incentive to deviate at $I_3$.

Finally, consider the information set $I_4$ before the replica sends a $newview$ message. By the discussion of $I_1$ above, the replica has no incentive to choose a $pQC$ or $cQC$ that does not satisfy the protocol requirements. The expected utility gain from honestly sending a $newview$ message is at least $(1-\gamma)r_V-c_S$. If it does not send a $newview$ message, then the expected utility gain is $0$. Therefore, as long as $r_V>\frac{3}{2}c_S$, a rational replica has no incentive to deviate at $I_4$.

Combining the above conditions proves the lemma.
\end{proof}

We then consider information sets related to starting an epoch. The following lemmas show that a rational replica has no incentive to deviate from validating $start$ messages or from including the required $eQC$ and $sQC$ in proposed blocks.

\begin{lemma}
\label{lem:epoch-start}
A rational replica has no incentive to deviate from the protocol-specified behavior for starting an epoch if $r_C>3n(2f+1)c_V$.
\end{lemma}

\begin{proof}
Consider a rational replica $i\in\mathcal{R}_e$ and an information set $I$ where it has received $2f+1$ $start$ messages. Let $\gamma'\geq \frac{1}{2f+1}$ denote the posterior probability used in the following deviation analysis. We first note several equivalent honest strategies that avoid unnecessary verification. Replica $i$ may enter the epoch after receiving $f+1$ $start$ messages and construct the $sQC$ later when acting as a leader, since at least one such message is from a rational replica in epoch $e-1$, which suffices to ensure that the remaining replicas in $\mathcal C_e$ enter epoch $e$ on time by \Cref{lem:epoch_sync}. It may also postpone the verification of the $eQC$ until it is first needed. Similarly, when a valid $cQC$ is needed, $i$ only needs to verify candidate $cQCs$ until finding a valid one, rather than verifying all of them. These strategies only avoid redundant verification and do not change the protocol outcome. 

We first consider the verification for constructing a valid $sQC$. Verifying the required $\sign{start,e,i}{*}$ signatures, together with a valid $eQC$ and $cQC$, costs at most $3nc_V$. If $i$ omits the required verification of the $start$ signatures, then when it later acts as a leader, its proposed block is invalid with probability at least $\gamma'$. Hence, this deviation incurs an expected utility loss of at least $\gamma' r_C-3nc_V$.\footnote{In fact, an invalid block cannot obtain rewards in any phase. We only use $r_C$ to derive a sufficient condition and simplify the presentation. The same convention is used in the following derivations.}

We next consider the verification of a valid $cQC$ before sending a $newview$ message. Among any $2f+1$ received start messages, at least $f+1$ are sent by rational replicas and therefore carry valid $cQCs$. If these candidates are examined in a uniformly random order without replacement until the first valid one is found, the expected number $X$ of verifications satisfies $\mathbb{E}[X]\leq\frac{(2f+1)+1}{(f+1)+1}=\frac{2f+2}{f+2}<2.$ Thus, the expected verification cost is less than $2c_V$. If $i$ instead sends a $newview$ message without confirming a valid $cQC$, the message is invalid with probability at least $\gamma'/n$, yielding an expected utility loss of at least $\frac{\gamma'}{n}r_C-2c_V.$

Finally, if a rational leader broadcasts a block without confirming a valid $eQC$, the block is invalid with probability at least $\gamma'$, while the required verification costs at most $3nc_V$. The expected utility loss is therefore at least $\gamma' r_C-3nc_V$. 

Since $\gamma'\geq \frac{1}{2f+1}$, all these deviations are unprofitable if $r_C>3n(2f+1)c_V.$
\end{proof}

We finally discuss the remaining possible deviations and special cases to complete the proof of incentive compatibility.

\begin{lemma}
\label{lem:timing}
A rational replica has no incentive to deviate from the protocol-specified timing of sending and validating messages.
\end{lemma}

\begin{proof}
Under the POC belief, sending messages earlier or later cannot improve reward settlement and may prevent the leader from collecting votes from all rational replicas, or prevent leader messages from being received in time, thereby decreasing the expected utility. Therefore, a rational replica has no incentive to violate the protocol-specified timing.
\end{proof}

\begin{lemma}
\label{lem:pof}
A rational replica has no incentive to deviate from ignoring identified Byzantine replicas and submitting PoF transactions if $d>4nfc_S$.
\end{lemma}

\begin{proof}
Consider a rational replica $i\in\mathcal R_e$. After identifying another replica as Byzantine, sending messages to it or validating its messages only incurs additional cost. Hence, a rational replica has no incentive to continue interacting with it.

Next, consider an information set where a rational replica possesses at least one valid PoF from epoch $e$. Under the POC belief, replica $i$ cannot rely on other replicas to submit the PoF on its behalf. By sending the PoF transaction to at least $2f$ distinct leaders in epoch $e+1$, its expected utility gain is at least $\frac{d}{2n}-2fc_S$. As long as $d>4nfc_S$, a rational replica has an incentive to submit the PoF transaction.
\end{proof}

For the trivial case $\gamma=0$, where a rational replica has already identified all Byzantine replicas in the epoch, it need not validate messages from the remaining rational replicas, which satisfies the condition of equivalent honesty. The above lemmas still hold in this case after removing the unnecessary validation of messages from non-Byzantine replicas and unnecessary communication with identified Byzantine replicas.

\IC*

\begin{proof}
Consider any rational replica $i$ in epoch $e$. \Cref{lem:epoch-end,lem:leader-end,lem:replica-end,lem:leader-normal,lem:replica-normal,lem:epoch-start,lem:timing,lem:pof} classify the information sets of replica $i$ throughout protocol execution and establish sufficient conditions under which deviations from the prescribed behavior cannot improve its expected utility, accounting for their effects on subsequent execution and incentive settlement. The conditions stated in the theorem imply all the sufficient conditions required by these lemmas\footnote{We additionally require $d>p_L$ so that the deposit is sufficient to enforce the penalty.}. Combining the deviation analyses over these classes of information sets, we obtain that, for any alternative strategy $\sigma_i'$,
$\bar{u}_i((\sigma_i^H,\vs{-i}^H)\mid I_e^0)\geq\bar{u}_i((\sigma_i',\vs{-i}^H)\mid I_e^0)$.
\end{proof}

\subsection{Proof of Incentive Security}
\label{app:is-proofs}

\IS*

\begin{proof}
Consider any epoch $e$ after GST and any Byzantine strategy profile $\vec{\sigma}_{\mathcal B}$, and suppose $|\mathcal B_e|=t\le f$. Let $m=3f+1-t$ denote the number of rational replicas in $\mathcal{C}_e$.

We first consider any type of $\beta$-dependent QC reward with base reward $r$. By ~\Cref{lem:honest_reward}, whenever a rational replica acts as the leader, all rational replicas' signatures are included in the corresponding reward-eligible QC, and the reward is eventually settled. To maximize the Byzantine reward share, it suffices to consider Byzantine strategies in which Byzantine leaders form QCs whenever possible and include all Byzantine signatures: omitting such QCs or replacing a Byzantine signature with a rational signature cannot increase the Byzantine reward share.

Among the first $n=3f+1$ reward-eligible views, there are $t$ Byzantine-leader views and $m$ rational-leader views. In a Byzantine-leader view, all $t$ Byzantine signatures are included. A valid QC additionally requires at least $2f+1-t$ rational signatures. Let $x_k\in[0,f]$ denote the number of additional rational signatures included beyond this minimum in the $k$-th Byzantine-leader view. The Byzantine replicas then obtain $tr$ from their signatures and $\beta x_k r$ from the Byzantine leader's linear reward, for a total of $(t+\beta x_k)r$.
In a rational-leader view, all $m$ rational signatures are included. Let $y_\ell\in[0,t]$ denote the number of Byzantine signatures included in the $\ell$-th rational-leader view. The corresponding QC therefore has size $m+y_\ell$, and the Byzantine replicas obtain $y_\ell r$ from it.

Let $X=\sum_{k=1}^{t}x_k\in[0,tf]$, and $Y=\sum_{\ell=1}^{m}y_\ell\in[0,tm]$. The Byzantine share of this type of QC reward is thus at most
\begin{equation}
g(X,Y)=\frac{t^2+\beta X+Y}{t(2f+1)+(1+\beta)X+m^2+\beta m(f-t)+(1+\beta)Y}
\end{equation}

The numerator is the total reward obtained by Byzantine replicas, while the denominator is the total reward distributed through these QCs.

We show that $g(X,Y)\leq \frac{t}{3f+1}$. Let $D$ denote the denominator of $g(X,Y)$. It suffices to show $n(t^2+\beta X+Y)\le tD$. Define $\Delta(X,Y)=tD-n(t^2+\beta X+Y)$. A direct simplification gives
\begin{equation}
\Delta(X,Y)=\Delta(tf,tm)+(\beta m-t)(tf-X)+(n-(1+\beta)t)(tm-Y)
\end{equation}

Since $m=n-t$, $t\le f$, and $\beta\ge 1$, we have $\beta m-t\ge m-t=n-2t>0$. Moreover, since $\beta\le 2$ and $t\le f$, we have $n-(1+\beta)t\ge n-3t\ge 1$. When $X=tf$ and $Y=tm$, every replica's signature is included in every corresponding QC. In this case the Byzantine reward share is exactly its committee fraction $t/n$, and hence $\Delta(tf,tm)=0$. Therefore, $\Delta(X,Y)\geq0$ for every $0\leq X\leq tf$ and $0\leq Y\leq tm$, which implies
\begin{equation}
g(X,Y)\le\frac{t}{3f+1}
\end{equation}

Thus, when $\beta\in[1,2]$, for every type of $\beta$-dependent QC reward, Byzantine
replicas obtain at most their initial committee fraction of the reward.

It remains to consider the $\beta$-independent rewards, namely $r_B$, $r_E$, and redistributed slashed deposits $d$. Both $r_B$ and $r_E$ are uniformly allocated among replicas in $\mathcal{L}_e$. Since every rational replica completes a block commit when acting as a leader in an epoch after GST, $\mathcal{L}_e$ contains all $m=3f+1-t$ rational replicas and at most $t$ Byzantine replicas. Hence, the Byzantine share of these rewards is at most $t/(3f+1)$. A slashed deposit is uniformly redistributed among the unslashed replicas in $\mathcal{L}_e\cup\mathcal{L}_{e+1}$. Among recipients in $\mathcal{C}_e$, all $m$ rational replicas are included, while at most $t$ Byzantine replicas can receive the reward, so the same bound holds for $d$.

Therefore, when $\beta\in[1,2]$, every reward component gives Byzantine replicas a share of at most $t/(3f+1)$. Revoking the rewards of slashed Byzantine replicas can only decrease their stake share. Consequently, we obtain
\[
\frac{\sum_{i\in\mathcal B_e}r_i((\vec{\sigma}_{\mathcal R}^H,\vec{\sigma}_{\mathcal B}),I_e^\infty)}
{\sum_{i\in\mathcal C_e}r_i((\vec{\sigma}_{\mathcal R}^H,\vec{\sigma}_{\mathcal B}),I_e^\infty)}
\leq \frac{t}{3f+1}.
\]
\end{proof}

\end{document}